\documentclass[preprint,12pt]{elsarticle}

\usepackage{amssymb}
\usepackage{amsmath}
\usepackage{url}
\def\href#1#2{\url{#1}}
\allowdisplaybreaks

\journal{Acta Astronautica}

\begin{document}

\begin{frontmatter}



\title{Optimal Task Assignment and Robust Tube-Based Formation Control for Multi-Agent Spacecraft Proximity Operations \& Docking}

\author[1]{Michael Wozniak\textsuperscript{1}}
\ead{mwnkf@mst.edu}

\author[1]{Smriti Nandan Paul\textsuperscript{2}}
\ead{smritinandan.paul@mst.edu}

\affiliation[1]{
  organization={Department of Mechanical and Aerospace Engineering, Missouri University of Science and Technology},
  city={Rolla},
  postcode={65409},
  state={MO},
  country={United States}
}

\fntext[1]{Voluntary Research Assistant, Department of Mechanical and Aerospace Engineering, Missouri University of Science and Technology, Rolla, MO 65409.}
\fntext[2]{Assistant Professor, Department of Mechanical and Aerospace Engineering, Missouri University of Science and Technology, Rolla, MO 65409.}
\begin{abstract}
Formations of cooperating chaser spacecraft can support debris removal and on-orbit servicing, but using them requires deciding which chasers dock while the others hold formation. This paper compares three rules for selecting two docking chasers from a formation of eight. The first selects the two closest chasers. The second ranks chasers by a single-agent calculus of variations (COV) cost. The third scores pairs with a joint COV cost that includes docking ports and a collision penalty. A linearized Kalman filter estimates the relative states before assignment, and the closed-loop simulations start from the estimated state. One tube-based robust model predictive controller (TRMPC) guides the docking pair, and a second returns each remaining chaser to its station. Over 100 simulated formations, the closest-agent, single-agent, and joint rules dock in 81, 87, and 83 cases. The first two rules select different pairs in 30 formations. In the 14 of these where both pairs dock, single-agent COV lowers control effort by 11\% and tracking cost by 17\% at the median. When a minimum separation of 2 m between all chasers is also required, the three rules succeed in 42, 42, and 36 cases, and the fleet separation fell below 2 m in 131 of the 251 docked runs. The COV cost is therefore a useful criterion for assigning docking roles, and fleet-wide separation requires better prediction of neighboring spacecraft.
\end{abstract}




\end{frontmatter}



\section{Introduction}\label{sec:intro}
\subsection{Motivation}
As the global space economy grows, the number of launches continues to rise and the quantity of objects in orbit is rapidly increasing. The most recent estimate from ESA's space debris environment model reports that there are currently 54,000 space objects greater than 10\,cm in diameter, and that an average of 10.5 non-deliberate fragmentation events have occurred per year over the past 20 years \cite{ESAspaceenvreport}. Further, an audit performed by the NASA Office of Inspector General evaluated risks posed by orbital debris and found that both high compliance with disposal guidelines and active removal of defunct spacecraft are needed to slow the growth of orbital debris and protect functioning spacecraft \cite{NASAAudit}. To address this demand for active space debris removal capabilities, high-integrity control \& estimation technologies are needed.  
\subsection{Related Work}\label{sec:relatedwork}
\indent Optimal estimation methods such as Least-Squares Estimation \& Kalman filtering are often used in applications of Initial Orbit Determination (IOD) for estimating the exact orbit of a spacecraft based on a series of measurements/pose estimates. Estimation algorithms for IOD are motivated by the objective of tracking an object and maintaining accuracy in its estimate for debris cataloging and collision analysis \citep{debriscataloging_martinez}. Existing examples include least-squares algorithms for IOD that fit single-track radar measurements with a linearized method and approximated $J_2$ dynamics \cite{MONTILLA20244968}, Least-Squares estimation using GPS receiver data and orthogonal transformations \cite{pardal2009recursive}, and Recursive Least-Squares in sequential form with a propagation step (the Kalman filter algorithm) using state transition matrices to propagate estimates \cite{Montenbruck2000}.
\newline
\indent Calculus of Variations (COV) is a common method to solve the optimal control input for spacecraft trajectory planning. For example, COV originally demonstrated that minimum-fuel problems result in bang-bang control \cite{kirk2004optimal}. COV formulations may also account for dynamic constraints, obstacle avoidance, trade-off fuel consumption, and obstacle clearance distance as demonstrated in \cite{henshaw2010variational, fejzic2008development}. \newline
\indent A robust optimal control method for controlling spacecraft in docking maneuvers is Model Predictive Control (MPC), which effectively facilitates obstacle avoidance, satisfaction of reconfigurable constraints, and some robustness to modeling error by repeatedly computing an optimal control sequence over a finite horizon and applying only the first element \cite{weissMPC}. A variant of MPC is Tube-based MPC, which tightens state and control constraints within a bounded tube to guarantee constraint satisfaction, especially when subject to disturbances \cite{LANGSON2004125}. Tube-based Robust Model Predictive Control (TRMPC) has been shown to perform autonomous spacecraft docking in simulation and in hardware experiments \cite{mammarella}. \newline
\indent Assigning agents to tasks is commonly posed as a task-allocation problem for cooperative multi-vehicle systems, in which trajectory costs are computed for candidate assignments and an assignment problem is then solved to minimize the overall cost \cite{Bellingham2003}; for spacecraft formation reconfiguration, \cite{lee2007combinatorialoptimalcontrolproblem} couples an inner optimal-control computation of the cost of each assignment with an outer combinatorial optimization. The present work follows this cost-then-assign structure but applies it to selecting which subset of a formation should dock with a target while the remaining spacecraft hold station, uses a continuous-time COV cost whose collision-avoidance penalty enters the costate equations, and evaluates the resulting assignment in closed loop with a tube-based MPC. Dynamics-aware assignment has also been combined with sequential convex programming trajectory optimization for spacecraft swarms using distributed auction assignment \cite{morgan2016swarm}; the present work instead selects a docking subset with a continuous-time optimal-control cost and evaluates it inside a tube-based MPC.
\subsection{Contributions}
The present work follows the cost-then-assign structure of these approaches but applies it to selecting a docking subset, uses a continuous-time COV cost whose collision-avoidance penalty enters the costate equations, and evaluates the resulting assignment in closed loop with a tube-based MPC. The first contribution of this work is a multi-agent application of linearized Kalman filtering, in which batches of measurements received from other agents are translated to a common frame to estimate the target state before docking and supply initial states for the COV assignment and the model predictive controllers. The second contribution of this work is a COV-based approach to task assignment, using optimal cost functionals derived from calculus of variations to select which subset of spacecraft in a formation should jointly approach and dock with a target under inter-agent collision-avoidance penalties. The third contribution of this work is a pair of TRMPC formulations for multi-agent docking and station keeping, with different objectives and constraint sets for the docking pair and the station-keeping agents; both use tightened constraints on control, terminal-velocity, and separation, and collision avoidance is exercised between all docking and station-keeping agents. The fourth contribution of this work is the end-to-end integration of optimal estimation \& control technologies that provide promising direction for successful application in spacecraft docking and/or debris removal missions, with representative estimates feeding the COV assignment and the TRMPC simulations. The fifth contribution of this work is a closed-loop statistical evaluation over 100 randomized formation initial conditions, solidifying whether COV-based task assignment improves TRMPC docking performance relative to a closest-agent baseline, and whether the COV cost accurately predicts closed-loop cost. 

The remainder of the paper is organized as follows: Section \ref{sec:pf} states the problem, Section \ref{sec:optestcontrol} presents the algorithms and solution methods, Section \ref{sec:simresults} presents the simulation results, and Section \ref{sec:conclusion} states conclusions and future work.





\section{Problem Formulation}\label{sec:pf}
\begin{figure}[!h]
    \centering
    \includegraphics[width=.75\linewidth]{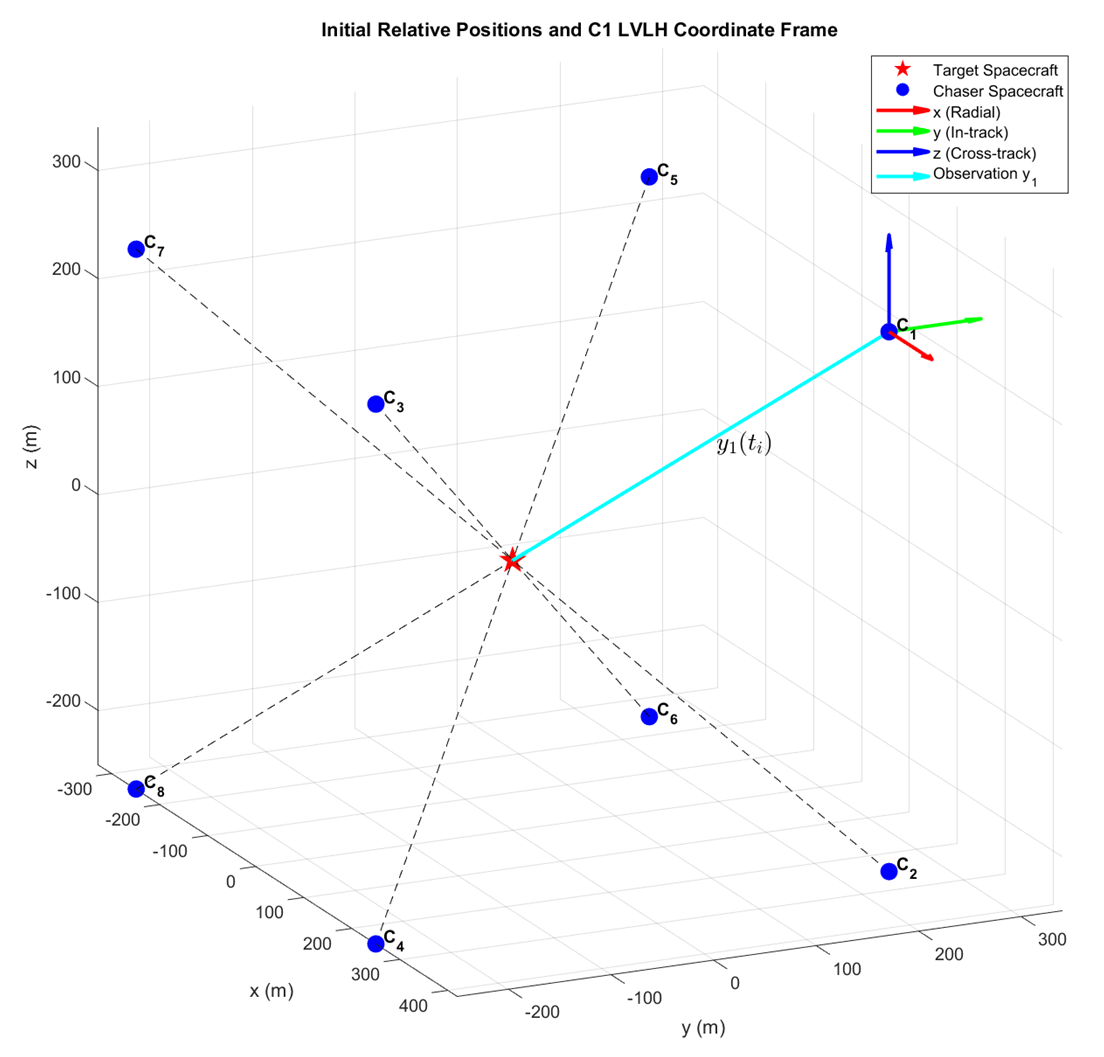}
    \caption{Chaser Spacecraft Formation \& LVLH Frame on $\textbf{C}_1$}
    \label{fig:lvlhframe}
\end{figure}

Consider the chaser spacecraft \(\textbf{C}_1, \textbf{C}_2,...,\textbf{C}_8\) in Low-Earth Orbit (LEO) that seek to dock with a target spacecraft \(\textbf{T}_1\) that is also in LEO. The translational dynamics of these spacecraft can be described by the linearized Clohessy-Wiltshire (CW) equations of motion \cite{clohessy1960}:
\begin{align}
    \ddot{x}-2n\dot{y}-3n^2x=0\\
    \ddot{y}+2n\dot{x}=0\\
    \ddot{z}+n^2z=0
\end{align}
The dynamics can be represented as $\dot{\textbf{x}}=A\textbf{x}+B\textbf{u}$ where the state representation \({\textbf{x}}\) is the relative position \& velocity between the chaser and the target, ${\textbf{x}}=[x\ y\ z\ \dot{x}\ \dot{y}\ \dot{z}]^T$. The chaser spacecraft are controlled using thrust burning in three orthogonal directions, therefore $\textbf{u}=[u_1\ u_2\ u_3]^T$ where $u_1,u_2,u_3$ are control accelerations (m/s$^2$) in the $x,y,z$ directions respectively. The local-vertical local-horizontal (LVLH) frame is centered on the target with $x$ radial, $y$ in-track, and $z$ cross-track, and $\textbf{x}$ is the chaser state minus the target state. The equations assume a circular target orbit, two-body gravity without $J_2$ or drag, and separations small compared with the orbital radius; the simulation plant propagates the nonlinear two-body relative dynamics, while the estimator, COV, and TRMPC use the linearized model. The Clohessy-Wiltshire equations can therefore be fully defined as:
\begin{equation*}
\resizebox{\ifdim\width>\linewidth\linewidth\else\width\fi}{!}{$\displaystyle
\begin{bmatrix} 
\dot{x} \\ 
\dot{y} \\ 
\dot{z} \\ 
\ddot{x} \\ 
\ddot{y} \\ 
\ddot{z} \\ 
\end{bmatrix}=
\begin{bmatrix} 
0 & 0 & 0 & 1 & 0 & 0 \\ 
0 & 0 & 0 & 0 & 1 & 0 \\ 
0 & 0 & 0 & 0 & 0 & 1 \\ 
3n^2 & 0 & 0 & 0 & 2n & 0 \\ 
0 & 0 & 0 & -2n & 0 & 0 \\ 
0 & 0 & -n^2 & 0 & 0 & 0 
\end{bmatrix}
\begin{bmatrix}
x \\ 
y \\ 
z \\ 
\dot{x} \\ 
\dot{y} \\ 
\dot{z} \\ 
\end{bmatrix}+
\begin{bmatrix} 
0 & 0 & 0\\
0 & 0 & 0\\
0 & 0 & 0\\
1 & 0 & 0\\
0 & 1 & 0\\
0 & 0 & 1\\
\end{bmatrix}
\begin{bmatrix}
u_1 \\ 
u_2 \\ 
u_3 \\
\end{bmatrix}
$}
\end{equation*}
where the constant $n=\sqrt{\mu/a^3}$ is the mean motion of the target's circular orbit of radius $a=R_E+h$; this work uses $n=0.00113\ \mathrm{s^{-1}}$ for Low-Earth Orbit, which corresponds to an altitude of approximately $405$ km ($\mu=3.986\times10^{14}\ \mathrm{m^3/s^2}$). The initial and final state for chaser spacecraft in the docking configuration are:
\begin{align}
    \textbf{x}_0=[x_0\ y_0\ z_0\ \dot{x}_0\ \dot{y}_0\ \dot{z}_0]^T\\
    \textbf{x}_f=[x_f\ y_f\ z_f\ \dot{x}_f\ \dot{y}_f\ \dot{z}_f]^T=[0\ 0\ 0\ 0\ 0\ 0]^T
\end{align}
where a zero-vector final state implies the chaser has reached the target with zero terminal relative velocity, and the initial state vector will be tabulated in Section \ref{sec:optestcontrol} and later subjected to an initial sweep presented in Section \ref{sec:lhs}. This target-center state is used as an idealization in the single-agent COV, whereas the two docking chasers terminate at the distinct docking ports $\textbf{x}_{port,1}=[1.5\ 0\ 0\ 0\ 0\ 0]^T$ and $\textbf{x}_{port,2}=[-1.5\ 0\ 0\ 0\ 0\ 0]^T$ (positions in m, velocities in m/s), separated by more than $d_{min}$, in the dual-agent COV, TRMPC1, and the closed-loop evaluation. The lower-indexed chaser of a selected pair is assigned to port 1 and the higher-indexed chaser to port 2. This index-based assignment is held fixed throughout.\newline
\indent The chaser spacecraft are subject to constraints on both the state and the control. The state is constrained by a maximum contact velocity $v_{max}$ which is necessary to avoid damaging the chaser spacecraft or the target. This constraint will be represented as a boundary condition in the task assignment COV and a constraint of the general form $E\textbf{V}\leq W$ in the MPC. A minimum separation $d_{min}$ is also enforced between the two chasers selected for docking and between each docking chaser and each station-keeping chaser, preventing collisions throughout the maneuver. No keep-out zone around the target body or approach-corridor constraint is imposed. The control is subject to the per-axis bound $|u_i| \leq u_{max}$ for $i=1,2,3$; its upper side is represented as shown below, and the lower side $-u_i-u_{max}\leq 0$ is treated identically:
\begin{align}
    u_i \leq u_{max} \xrightarrow{}
    u_i - u_{max} \leq 0 \\
    \text{Let } u_i - u_{max}=c_i \text{ for i=1,2,3}\\
    C=[c_1\ c_2\ c_3]^T\label{eq:uconstraint}
\end{align}
\indent Under the specified dynamics and constraints, the chaser spacecraft formation has the objectives of estimating the relative position between the target and each chaser, determining which two agents would most efficiently dock, then optimally deploying the two assigned agents to dock with the target spacecraft while the other observer agents, which drift uncontrolled during the estimation window, return to and hold their initial positions. Estimation is performed during the $1200$ s observation window preceding docking and its final estimate is handed to the assignment and control algorithms as the initial state. \newline
\indent The chaser spacecraft in the formation will start with the initial state values shown in Table \ref{table:initvalues} which define a designed scenario with separations of a few hundred meters. Recall that each agent's state vector of position \& velocity is relative between itself and the target spacecraft. The formation is in a cubic configuration as shown in Fig. \ref{fig:lvlhframe} with nonzero relative initial velocities in all directions, and the chasers are uncontrolled during the estimation window and drift accordingly. Observe that a coordinate frame has been prescribed on Agent 1 to facilitate each agent's estimates being translated into an LVLH frame of known position to ensure inputs to the estimation algorithm are in the same frame. Table \ref{table:initvalues} defines the baseline formation; Section \ref{sec:lhs} varies the initial velocity directions across 100 formations. \newline
\begin{table}[!h]
\renewcommand{\arraystretch}{1.2}
\caption{Initial Values of Relative Position/Velocity between Chaser \& Target Spacecraft}
\label{table:initvalues}
\centering
\resizebox{\ifdim\width>\linewidth\linewidth\else\width\fi}{!}{%
\begin{tabular}{lcccccc}
\hline
\textbf{Agent} & \textbf{$x_0$ (m)} & \textbf{$y_0$ (m)} & \textbf{$z_0$ (m)} & \textbf{$\dot{x}_0$ (m/s)} & \textbf{$\dot{y}_0$ (m/s)} & \textbf{$\dot{z}_0$ (m/s)} \\ \hline
$\textbf{C}_{1}$ & $250$  & $250$  & $250$  & $0.2$  & $0.2$ & $0.2$  \\
$\textbf{C}_{2}$ & $250$  & $250$  & $-250$ & $-0.2$ & $0.2$ & $-0.2$ \\
$\textbf{C}_{3}$ & $250$  & $-250$ & $250$  & $0.2$  & $0.2$ & $0.2$  \\
$\textbf{C}_{4}$ & $250$  & $-250$ & $-250$ & $-0.2$ & $0.2$ & $-0.2$ \\
$\textbf{C}_{5}$ & $-250$ & $250$  & $250$  & $0.2$  & $0.2$ & $0.2$  \\
$\textbf{C}_{6}$ & $-250$ & $250$  & $-250$ & $-0.2$ & $0.2$ & $-0.2$ \\
$\textbf{C}_{7}$ & $-250$ & $-250$ & $250$  & $0.2$  & $0.2$ & $0.2$  \\
$\textbf{C}_{8}$ & $-250$ & $-250$ & $-250$ & $-0.2$ & $0.2$ & $-0.2$ \\ \hline
\end{tabular}}
\end{table}
\section{Algorithms \& Solution Methods}\label{sec:optestcontrol}
This section presents the algorithms and solution methods in the order in which they execute. Multiple agents concurrently collect measurements of a target spacecraft over the estimation window $t_{est}=1200$ seconds and share local real-time estimates in a multi-agent linearized Kalman filter (Section \ref{alg:iod}). At the end of the estimation period, the chaser spacecraft are sufficiently confident in their estimate of the target's position, and the estimated relative states become the initial conditions for the remaining algorithms. A COV optimization is performed to determine which two agents should dock (Sections \ref{sec:singlecov_alg_selection} and \ref{sec:dualcov_alg_selection}). Three assignment strategies are compared: the two agents closest to the target (Case~I), the two agents with the lowest independent single-agent COV cost (Case~II), and the pair with the lowest joint dual-agent COV cost including a collision-avoidance penalty (Case~III). Finally, two TRMPC algorithms are applied to the spacecraft formation (Section \ref{sec:mpc}); one TRMPC instance is designed for the dual spacecraft system of the two assigned agents to safely dock, and another TRMPC controller is instantiated on all observer spacecraft to perform station keeping and maintain their initial positions. The elements developed in this work are the COV assignment criterion, in single-agent and joint dual-agent form, the two distinct TRMPC formulations with their different objectives and constraint sets, and the collision avoidance coupling all eight agents; the Kalman filter follows the standard linearized formulation and supplies the states on which the COV and TRMPC operate.

\subsection{Multi-Agent Linearized Kalman Filter for Orbit Determination}\label{alg:iod}
Consider $8$ agents under the problem formulation described in Section \ref{sec:pf}. The true state of the target as governed by the CW equations can be computed based on the initial state and a state transition matrix $\Phi(t_i,t_0)$, which propagates the target position forward from time $t_0$ (the start of the estimation window) to time $t_i\in[t_0,t_{est}]$, as set forth in \cite{OMforEngineers}:
\begin{align}
    \textbf{x}_{target}(t_i)=\Phi(t_i,t_0)\textbf{x}_{0}
\end{align}
\indent Each agent $\textbf{C}_k$ is simultaneously measuring the relative position of the target spacecraft with respect to itself and broadcasting its own local estimate to the other agents in the formation. The measurement model for each agent $\textbf{C}_k$ at time $t_i$ can therefore be defined by:
\begin{align} 
    y_k(t_i) = R_{C_1/C_k}(t_i) \left[ M \left( \textbf{x}_{target}(t_i) - \textbf{x}_k(t_i) \right) \right] + v_k(t_i)
\end{align}
where $\textbf{x}_{target}(t_i)$ and $\textbf{x}_k(t_i)=\Phi(t_i,t_0)(\textbf{x}_k(t_0)-\textbf{x}_1(t_0))$ are the target and chaser $\textbf{C}_k$ states relative to $\textbf{C}_1$, so that their difference is the target position relative to $\textbf{C}_k$ (chaser states are known from the broadcast own-position solutions and assumed error-free), position is being measured therefore $M=[I_3 \ \ 0]$, $R_{C_1/C_k}(t_i)$ is the Direction Cosine Matrix (a rotation about the orbit normal by the angle subtended by the along-track offset between $\textbf{C}_1$ and $\textbf{C}_k$) that transforms the measurement from agent $\textbf{C}_k$ to the LVLH frame on Agent $\textbf{C}_1$, and $\textbf{v}_k\sim\mathcal{N}(\textbf{0},2.25^2I_3)\ \mathrm{m}^2$ quantifies the accuracy of each sensor, with a standard deviation of $2.25$ m taken as an assumption. \newline
\indent Measurements are taken at a sampling period of approximately $1$ s over the estimation window $[t_0,t_{est}]$. A Kalman filter for orbit determination is derived in \cite{Montenbruck2000}, and the governing equations are shown in Equations \ref{eq:state_pred}-\ref{eq:cov_corr}:
\begin{subequations}
\label{eq:LKF_algorithm}
\begin{align}
    \intertext{\textit{Time Update: State and Covariance Prediction}}
    \mathbf{x}_i^- &= \mathbf{x}_i^{ref} + \Phi_i(\mathbf{x}_{i-1}^+ - \mathbf{x}_{i-1}^{ref}) \label{eq:state_pred} \\
    \mathbf{P}_i^- &= \Phi_i \mathbf{P}_{i-1}^+ \Phi_i^T + \mathbf{Q}_i \label{eq:cov_pred}
    \intertext{\textit{Kalman Gain Calculation}}
    \mathbf{K}_i &= \mathbf{P}_i^- \mathbf{G}_i^T \left( \mathbf{W}_i^{-1} + \mathbf{G}_i \mathbf{P}_i^- \mathbf{G}_i^T \right)^{-1} \label{eq:Kalman_gain}
    \intertext{\textit{Measurement Update: State and Covariance Correction}}
    \mathbf{x}_i^+ &= \mathbf{x}_i^- + \mathbf{K}_i \Bigl[ \mathbf{y}_k(t_i) - g_i(\mathbf{x}_i^{ref})\nonumber\\&\qquad - \mathbf{G}_i(\mathbf{x}_i^- - \mathbf{x}_i^{ref}) \Bigr] \label{eq:state_corr} \\
    \mathbf{P}_i^+ &= (\mathbf{I} - \mathbf{K}_i \mathbf{G}_i) \mathbf{P}_i^- \label{eq:cov_corr}
\end{align}
\end{subequations}
\indent The variables used in the Kalman filter for IOD are defined as follows: the predicted and corrected state vectors at time $t_i$ are $\mathbf{x}_i^-, \mathbf{x}_i^+$; the reference state $\mathbf{x}_i^{\mathrm{ref}}$ is the nominal state at time $t_i$ from propagating the initial guess $\mathbf{x}_0^{\mathrm{ref}}$ through the CW equations; the nominal measurement $g_k(\mathbf{x}_i^{\mathrm{ref}})$ is the predicted observation; the error covariance matrices before and after the measurement update are $\mathbf{P}_i^-, \mathbf{P}_i^+$; the process and measurement noise are $\mathbf{Q}_i$ and $\mathbf{W}_i^{-1}$, respectively; the Kalman gain matrix $\mathbf{K}_i$ determines the weight of new measurements; and the measurement Jacobian of agent $\mathbf{C}_k$ is $\mathbf{G}_k = R_{C_1/C_k}M$ for position-only measurements, with nominal measurement
\[
  g_k(\mathbf{x}_i^{\mathrm{ref}}) = R_{C_1/C_k}M\bigl(\mathbf{x}_i^{\mathrm{ref}} - \mathbf{x}_k(t_i)\bigr).
\]\newline
\indent Finally, note that the system performs a multi-agent block update. At each sampling iteration, all agents' measurements are translated into the LVLH frame fixed on $\textbf{C}_1$ and stacked, allowing a single agent to perform the estimation and transmit real-time position estimates to all agents. In the implementation, the stacked update is applied as sequential per-agent measurement updates within each sampling iteration, which is algebraically equivalent to a single stacked update for independent measurement noise.\newline
\indent The filter provides the states used by every later algorithm. With $\hat{\textbf{x}}_T(t_{est})$ the estimate of the target state relative to $\textbf{C}_1$ at the end of the estimation period, the post-estimation state of each chaser relative to the target is
\begin{align}
    \textbf{x}_k(t_{est})=\Phi(t_{est},t_0)\left(\textbf{x}_k(t_0)-\textbf{x}_1(t_0)\right)-\hat{\textbf{x}}_T(t_{est})\label{eq:postest}
\end{align}
which is the initial condition of each COV problem and of each TRMPC simulation. The closed-loop plant is initialized at this state, so the estimation error is not carried into the closed-loop simulation, and the controllers treat it as the exact state. The initial positions $\textbf{x}_k(t_0)$ are the station-keeping references of TRMPC2.
\subsection{Single-Agent Calculus of Variations for Optimal Docking Assignment}\label{sec:singlecov_alg_selection}

Consider the chaser spacecraft formation defined in Section \ref{sec:pf}. More than one chaser spacecraft can provide redundancy and ensure multiple close-proximity observations are available for pose estimation \cite{multiAgentEstimateImprovement}. To ensure collision avoidance and the ability to safely dock, only a small subset of the spacecraft formation should approach the target, while the other agents remain in their initial position and continue estimating position. A COV approach can be employed to optimally select which chasers should approach the target. This shall involve computing the minimum cost for each chaser spacecraft to approach the target while satisfying safety constraints, then selecting the two spacecraft with the lowest cost to approach the target. While the agent's control inputs will be ultimately determined from TRMPC in the full implementation, the optimal solutions from COV are still relevant because they strategically determine which agents are in an optimal initial state to approach the target. The COV trajectories are used only to rank candidates and are not tracked by the controller. \newline
\indent For optimal task selection, the cost function will be formulated to minimize the control effort:
\begin{align}
    J=\frac{1}{2}\int_{t_0}^{t_f}\textbf{u}^T\textbf{u}dt
\end{align}
\indent For the system dynamics, note that $f=\dot{\textbf{x}}$ and recall the dynamics definition specified in Section \ref{sec:pf}. The final time will be fixed, specified as $t_f=1200 s$ (measured from the start $t_0=0$ of the docking maneuver, i.e., from the post-estimation handoff), which is a long thrust burning duration without risk of over-saturating the control inputs. A fixed final time is also ideal considering that the agents should reach the target spacecraft at the same time to synchronize the multi-agent docking process (the stacked TRMPC1 formulation couples the two agents but does not enforce simultaneous arrival). Recall the initial \& final conditions below, where $\textbf{x}_0$ is the post-estimation state of Eq. \ref{eq:postest} (the formation of Table \ref{table:initvalues} propagated over the estimation window), and $t_0$ and $t_f=1200$ s below denote the start and end of the docking maneuver.
\begin{align}
    \textbf{x}(t_0)=[x_0\ y_0\ z_0\ \dot{x_0}\ \dot{y_0}\ \dot{z_0}]^T\\
    \textbf{x}(t_f)=[x_f\ y_f\ z_f\ \dot{x}_f\ \dot{y}_f\ \dot{z}_f]^T=[0\ 0\ 0\ 0\ 0\ 0]^T
\end{align}
\indent This constrained optimization problem can be solved using a COV approach \cite{Bryson1969}. First, the Hamiltonian can be formulated as follows, accounting for the inequality constraints on the control as formulated in Equation \ref{eq:uconstraint}:
\begin{align}
    H=L+\lambda^Tf+\mu^T C\\=\frac{1}{2}\textbf{u}^T\textbf{u}+\lambda^Tf+\mu^T(\textbf{u}-\textbf{1}_{3\times1}u_{max})
\end{align}
Expanding the definition of the control vector \& constraints: 
\begin{align}
    H=\frac{1}{2}(u_1^2+u_2^2+u_3^2)+\lambda_1\dot{x}+\lambda_2\dot{y}+\lambda_3\dot{z}+\lambda_4\ddot{x}+\lambda_5\ddot{y}+\lambda_6\ddot{z}+\nonumber\\
    \mu_1(u_1-u_{max})+\mu_2(u_2-u_{max})+\mu_3(u_3-u_{max})
\end{align}
Finally, inserting the acceleration definitions, the full Hamiltonian definition becomes:
\begin{align}
  H &= \frac{1}{2}(u_1^2+u_2^2+u_3^2) + \lambda_1\dot{x} + \lambda_2\dot{y} + \lambda_3\dot{z} \nonumber\\
    &\quad + \lambda_4(3n^2x+2n\dot{y}+u_1) + \lambda_5(-2n\dot{x}+u_2) + \lambda_6(-n^2z+u_3) \nonumber\\
    &\quad + \mu_1(u_1-u_{\max}) + \mu_2(u_2-u_{\max}) + \mu_3(u_3-u_{\max}).
\end{align}

Considering the necessary conditions, first recall $\dot{{\lambda}}(t)=-[\frac{\partial H}{\partial x}]^T$ and differentiate the Hamiltonian with respect to each state element:
\begin{align}
    \dot{\lambda}(t) = \begin{bmatrix}
        -3n^2\lambda_4 \\
        0 \\
        n^2\lambda_6 \\
        -\lambda_1 + 2n\lambda_5 \\
        -\lambda_2 - 2n\lambda_4 \\
        -\lambda_3
    \end{bmatrix}
\end{align}

Next, because all six terminal states are specified by $\textbf{x}(t_f)=\textbf{x}_f$, no transversality condition applies to $\lambda(t_f)$; the six terminal state conditions take its place as boundary conditions of the TPBVP, and $\lambda(t_f)$ is determined by the solution.

Finally, consider $\frac{\partial H}{\partial u}=0$ and observe the same general form will be obtained for all control elements $i=1,2,3$.
\begin{align}
    0=\frac{\partial}{\partial u_i} \left[\frac{1}{2}(u_i^2)+\mu_i(u_i-u_{max})+\lambda_{i+3}u_i+... \right]\\
    0=u_i+\lambda_{i+3}+\mu_i\xrightarrow{}u_i^*=-\mu_i-\lambda_{i+3}\text{ for }i=1,2,3
\end{align}
where separate nonnegative multipliers $\mu_i^+$ and $\mu_i^-$ enforce the upper bound $u_i-u_{max}\leq0$ and the lower bound $-u_i-u_{max}\leq0$ (the lower-bound term is omitted from $H$ above for brevity), so that $u_i^*=-\lambda_{i+3}-\mu_i^++\mu_i^-$ with each multiplier nonzero only when its bound is active. Equivalently, minimizing $\frac{1}{2}u_i^2+\lambda_{i+3}u_i$ over $[-u_{max},u_{max}]$ gives $u_i^*=-\lambda_{i+3}$ if $|\lambda_{i+3}|\leq u_{max}$ and $u_i^*=-\mathrm{sgn}(\lambda_{i+3})\,u_{max}$ otherwise.\newline
\indent The two-point boundary value problem (TPBVP) is now fully formulated and can be solved using MATLAB's bvp4c \cite{bvp4c}. This algorithm iterates through each chaser with its post-estimation initial state (Eq. \ref{eq:postest}), computes the minimum-control solution, then returns the optimal $J^*$. The two chasers with the lowest $J^*$ values are assigned to dock with the target spacecraft (Case II). The solver is initialized with a straight-line state guess from $\textbf{x}_0$ to $\textbf{x}_f$ and zero costates, and the $n$ and $u_{max}$ from TRMPC are also used here.
\subsection{Dual-Agent Calculus of Variations for Optimal Docking Assignment}\label{sec:dualcov_alg_selection}
As demonstrated in Section \ref{sec:singlecov_alg_selection}, a COV approach can optimally select which pair of chasers should approach the target. The dual-agent framework will also compute the minimum cost for each candidate pair of chaser spacecraft to approach the target while satisfying safety constraints and select which pair has the lowest cost, but in a joint framework with stacked state and control vectors. The agents' control inputs in the dual case will also be determined from TRMPC in the full implementation, while the optimal solutions from COV are used to determine which pair of agents is in an optimal initial state to jointly approach the target.
\newline
\indent For optimal task selection, the cost function will be formulated to
minimize the joint control effort of both candidate agents while discouraging
proximity violations throughout the approach. To incorporate inter-agent
collision avoidance, a quadratic penalty is added directly to the
running cost $L$. Let the separation between any two agents $i$ and $j$ be defined as $r_{ij}(t)=\|\textbf{p}_i(t)-\textbf{p}_j(t)\|$, where
$\textbf{p}_i=[x_i\ y_i\ z_i]^T$, and
\begin{align}
    \rho_{ij}(t)
    =
    \frac{1}{2}\,\sigma_0\,
    \bigl[\max\!\bigl(0,\;d_{min}-r_{ij}(t)\bigr)\bigr]^2
\end{align}
where $\sigma_0>0$ is a tunable weight to place emphasis on whether minimizing control or maximizing separation is more important, and $d_{min}$ is the minimum
allowable separation. This function is zero when $r_{ij}\geq d_{min}$,
grows quadratically as agents approach, and is continuously differentiable, so that the costate right-hand side, which contains its gradient, is continuous and suitable for \text{bvp4c}. Let $\mathcal{S}$ denote the set of active
collision pairs. In this implementation $\mathcal{S}$ contains $1+6+6=13$
pairs: the two candidate chasers with each other, candidate~1 with each of
the six observer spacecraft, and candidate~2 with each of the six observer
spacecraft. The positions of the 6 observer agents are idealized to be fixed at their ideal position, which neglects that the observers drift uncontrolled during the estimation window and return to station only during the maneuver. The cost functional then becomes:
\begin{align}
    J=\int_{t_0}^{t_f}
    \left(
        \frac{1}{2}\textbf{u}^T\textbf{u}
        +\sum_{(i,j)\in\mathcal{S}}\rho_{ij}(t)
    \right)dt
\end{align}
\indent For the system dynamics, note that $f=\dot{\textbf{x}}$ and the
dynamics of the two candidate chaser agents are stacked into a joint state
vector. The final time will be fixed, specified as $t_f=1200$ s which allows
a long thrust burning duration without risk of over-saturating the control
inputs. A fixed final time is also ideal considering that the agents should
reach the target spacecraft at the same time to synchronize the multi-agent
docking process. Recall the initial \& final conditions below, where
$\textbf{x}_0$ is the post-estimation state of Eq. \ref{eq:postest}, and the
two candidate chasers are indexed by subscripts 1 and 2:
\begin{align}
    \textbf{x}(t_0)&=[x_{1,0}\ y_{1,0}\ z_{1,0}\ \dot{x}_{1,0}\ \dot{y}_{1,0}\ \dot{z}_{1,0}\nonumber\\
    &\quad x_{2,0}\ y_{2,0}\ z_{2,0}\ \dot{x}_{2,0}\ \dot{y}_{2,0}\ \dot{z}_{2,0}]^T\\
    \textbf{x}(t_f)&=[x_{d1}\ y_{d1}\ z_{d1}\ 0\ 0\ 0\nonumber\\
    &\quad x_{d2}\ y_{d2}\ z_{d2}\ 0\ 0\ 0]^T
\end{align}
where $x_{d1},y_{d1},z_{d1}$ and $x_{d2},y_{d2},z_{d2}$ are the positions
of the assigned docking ports on the target spacecraft for chasers 1 and 2
respectively, and the terminal velocities are driven to zero; the lower-indexed chaser of each candidate pair is assigned to port 1 and the other to port 2, so each pair is evaluated for this single assignment. The terminal velocity condition (zero) satisfies the contact-velocity bound $v_{max}$ of Section \ref{sec:pf}.\newline
\indent This constrained optimization problem can be solved using a COV
approach. Let the stacked control vector be
$\textbf{u}=[u_1\ u_2\ u_3\ u_4\ u_5\ u_6]^T$, where
$u_1=u_{x1},u_2=u_{y1},u_3=u_{z1}$ are the control accelerations of
chaser~1 and $u_4=u_{x2},u_5=u_{y2},u_6=u_{z2}$ are the control
accelerations of chaser~2. The Hamiltonian is formulated accounting for
the inequality constraints on the control and the augmented running cost that includes inter-agent collision avoidance:
\begin{align}
    H &= L_{aug}+\lambda^Tf+\mu^T C \nonumber\\
      &= \frac{1}{2}\textbf{u}^T\textbf{u}
         +\sum_{(i,j)\in\mathcal{S}}\rho_{ij}(t)
         +\lambda^Tf
         +\mu^T(\textbf{u}-\textbf{1}_{6\times1}u_{max})
\end{align}
Expanding the definition of the control vector \& constraints:
\begin{align}
    H={}&\frac{1}{2}\sum_{i=1}^{6}u_i^2+\sum_{(i,j)\in\mathcal{S}}\rho_{ij}(t)+\sum_{i=1}^{6}\mu_i(u_i-u_{max})\nonumber\\
    &+\lambda_1\dot{x}_1+\lambda_2\dot{y}_1+\lambda_3\dot{z}_1+\lambda_4\ddot{x}_1+\lambda_5\ddot{y}_1+\lambda_6\ddot{z}_1\nonumber\\
    &+\lambda_7\dot{x}_2+\lambda_8\dot{y}_2+\lambda_9\dot{z}_2+\lambda_{10}\ddot{x}_2+\lambda_{11}\ddot{y}_2+\lambda_{12}\ddot{z}_2
\end{align}
Finally, inserting the acceleration definitions for each agent, the full
Hamiltonian becomes:
\begin{align}
    H={}&\frac{1}{2}\sum_{i=1}^{6}u_i^2+\sum_{(i,j)\in\mathcal{S}}\rho_{ij}(t)+\sum_{i=1}^{6}\mu_i(u_i-u_{max})\nonumber\\
    &+\lambda_1\dot{x}_1+\lambda_2\dot{y}_1+\lambda_3\dot{z}_1+\lambda_4(3n^2x_1+2n\dot{y}_1+u_1)\nonumber\\
    &+\lambda_5(-2n\dot{x}_1+u_2)+\lambda_6(-n^2z_1+u_3)\nonumber\\
    &+\lambda_7\dot{x}_2+\lambda_8\dot{y}_2+\lambda_9\dot{z}_2+\lambda_{10}(3n^2x_2+2n\dot{y}_2+u_4)\nonumber\\
    &+\lambda_{11}(-2n\dot{x}_2+u_5)+\lambda_{12}(-n^2z_2+u_6)
\end{align}

Considering the necessary conditions, first recall
$\dot{\lambda}(t)=-[\frac{\partial H}{\partial x}]^T$. The penalty terms
$\rho_{ij}$ depend on position states only, so the velocity-costate
equations are unchanged from the unconstrained case. Differentiating the
Hamiltonian with respect to each velocity state gives the same six equations
as before for each agent. Differentiating with respect to the position
states picks up an additional term from $\rho_{ij}$. For a single pair
$(i,j)$ and position state $x_i$, letting
$s_{ij}=\max(0,\,d_{min}-r_{ij})$:
\begin{align}
  \frac{\partial\rho_{ij}}{\partial x_i}
  &= \sigma_0\,s_{ij}
     \cdot\underbrace{\frac{\partial s_{ij}}{\partial r_{ij}}}_{-1}
     \cdot\underbrace{\frac{\partial r_{ij}}{\partial x_i}}_{(x_i-x_j)/r_{ij}}
   = -\sigma_0\,s_{ij}\,\frac{x_i-x_j}{r_{ij}}, \nonumber\\
  -\frac{\partial\rho_{ij}}{\partial x_i}
  &= +\sigma_0\,s_{ij}\,\frac{x_i-x_j}{r_{ij}}.
\end{align}
The identical argument applies to $y_i$ and $z_i$. The full augmented
costate vector, combining CW terms with the summed CA corrections, is given below, with the shorthand $\kappa_{ij}=\sigma_0\max(0,\,d_{min}-r_{ij})/\max(r_{ij},\varepsilon)$:
\begin{align}
    \dot{\lambda}(t) = \begin{bmatrix}
        -3n^2\lambda_4 \\
        0 \\
        n^2\lambda_6 \\
        -\lambda_1 + 2n\lambda_5 \\
        -\lambda_2 - 2n\lambda_4 \\
        -\lambda_3 \\
        -3n^2\lambda_{10} \\
        0 \\
        n^2\lambda_{12} \\
        -\lambda_7 + 2n\lambda_{11} \\
        -\lambda_8 - 2n\lambda_{10} \\
        -\lambda_9
    \end{bmatrix}
    +
    \begin{bmatrix}
        \displaystyle\sum_{(1,j)\in\mathcal{S}}\kappa_{1j}(x_1-x_j)\\[6pt]
        \displaystyle\sum_{(1,j)\in\mathcal{S}}\kappa_{1j}(y_1-y_j)\\[6pt]
        \displaystyle\sum_{(1,j)\in\mathcal{S}}\kappa_{1j}(z_1-z_j)\\[6pt]
        0 \\ 0 \\ 0 \\
        \displaystyle\sum_{(2,j)\in\mathcal{S}}\kappa_{2j}(x_2-x_j)\\[6pt]
        \displaystyle\sum_{(2,j)\in\mathcal{S}}\kappa_{2j}(y_2-y_j)\\[6pt]
        \displaystyle\sum_{(2,j)\in\mathcal{S}}\kappa_{2j}(z_2-z_j)\\[6pt]
        0 \\ 0 \\ 0
    \end{bmatrix}
    \label{eq:lam_aug_full}
\end{align}
where $\varepsilon>0$ ($10^{-9}$ in the implementation) guards against division by zero. Because all twelve terminal states are fixed to the docking-port values, no transversality condition applies to $\lambda(t_f)$; the twelve terminal state conditions $\textbf{x}(t_f)=\textbf{x}_f$ serve as the boundary conditions of the TPBVP:
\begin{align}
    \textbf{x}(t_f)=\textbf{x}_f
\end{align}
Finally, because $\rho_{ij}$ does not depend on $\textbf{u}$, the
stationarity condition $\partial H/\partial u=0$ gives the same optimal
control law as the unconstrained case:
\begin{align}
    0=\frac{\partial}{\partial u_i}\left[\tfrac{1}{2}u_i^2
    +\mu_i(u_i-u_{max})+\lambda_{i+3}u_i+\cdots\right]
    &\text{ for }i=1,2,3\\
    0=\frac{\partial}{\partial u_i}\left[\tfrac{1}{2}u_i^2
    +\mu_i(u_i-u_{max})+\lambda_{i+6}u_i+\cdots\right]
    &\text{ for }i=4,5,6\\
    u_i^*=-\mu_i-\lambda_{i+3}&\text{ for }i=1,2,3\\
    u_i^*=-\mu_i-\lambda_{i+6}&\text{ for }i=4,5,6
\end{align}
which gives the full optimal control solution $u_1^*=-\mu_1-\lambda_4,\
u_2^*=-\mu_2-\lambda_5,\ u_3^*=-\mu_3-\lambda_6,\
u_4^*=-\mu_4-\lambda_{10},\ u_5^*=-\mu_5-\lambda_{11},\
u_6^*=-\mu_6-\lambda_{12}$. Separate upper and lower bound multipliers on each component exhibit the saturation of $-\lambda$ at $\pm u_{max}$, as seen in the single-agent case. Note that this dual-agent formulation
collapses to the single-agent problem, when the penalty is zero and the terminal state is the target center, by considering only
$u_1^*,u_2^*,u_3^*$ (equivalently, only states $1$ through $6$ and
costates $\lambda_1$ through $\lambda_6$), which is the solution for
the individual COV architecture. \newline
\indent The two-point boundary value problem (TPBVP) is now fully
formulated for the dual-agent system with inter-agent collision avoidance
and can be solved using MATLAB's \texttt{bvp4c}, where each candidate
pair of chasers is evaluated to compute the minimum-cost solution for
jointly approaching the target. The pair of chasers with the lowest
$J^*$ value is assigned to dock with the target spacecraft and can be
compared with the individual COV results. Note that the reported $J^*$ includes the accumulated collision-avoidance penalty, so a pair whose approach geometry brings it close to the other agents is penalized in the selection. The simulations use $\sigma_0=50$ and $d_{min}=2$ m, and the states are initialized along a straight line from $\textbf{x}(t_0)$ to $\textbf{x}(t_f)$ with zero costates.

\subsection{Tube-Based Robust Model Predictive Control for Multi-Agent Spacecraft Docking \& Station Keeping}\label{sec:mpc}
After the two optimal chasers for docking have been assigned, the next phase involves the design of two control algorithms. TRMPC is a method that is suitable for ensuring constraint satisfaction in a computationally efficient manner \cite{mammarella}, therefore two TRMPC controllers will be designed: one dual-system TRMPC designed for the two chasers docking with the target, and another TRMPC designed to hold the initial position (to be instantiated on each of the six chasers for station keeping). The motivation for station keeping is maintaining formation flight to avoid collision with the two docking spacecraft, while also remaining well-positioned for collecting position measurements. The docking controller will be referred to as TRMPC1 and the keeping controller will be TRMPC2. These TRMPCs are designed with reference to the derivation in \cite{mammarella}, and subsequent tailoring and configuring is performed for this specific problem. \newline
\indent Recall that the dynamics $\dot{\textbf{x}}=A\textbf{x}+B\textbf{u}$, state representation $\textbf{x}$, and control ${\textbf{u}}$ have already been set forth in Section \ref{sec:pf}. Design of the TRMPC2 controller may directly use the same dynamics already set forth, however the TRMPC1 controller vertically stacks the dynamics and control vectors of the two selected chaser agents $\textbf{C}_{sel,1},\textbf{C}_{sel,2}$ for docking so that their collision-avoidance constraint can be written on the stacked state:
\begin{align}
    \dot{{\textbf{x}}}_{TRMPC1}=\begin{bmatrix}\dot{\textbf{x}}_{sel,1}\\\dot{\textbf{x}}_{sel,2}\end{bmatrix}\\
    {\textbf{u}}_{TRMPC1}=\begin{bmatrix}{\textbf{u}}_{sel,1}\\{\textbf{u}}_{sel,2}\end{bmatrix}
\end{align}
where the $sel,1$ and $sel,2$ subscripts denote selected agents, and the individual dynamics and control of each selected agent are under the same respective formulations. (For brevity, the TRMPC1 derivation will now refer to $\dot{{\textbf{x}}}_{TRMPC1}$ and ${\textbf{u}}_{TRMPC1}$ as $\textbf{x}, \textbf{u}$ because the stacked vectors have been established). The matrices $H, G$ are defined under their standard MPC definitions and this implementation considers a window size of $N=12$ with a sampling period of $T_s=5$ s, i.e. a $60$ s prediction horizon. Note that $H$ and $G$ are constructed from the open-loop system matrices $A$ and $B$, as the nominal trajectory is optimized independently of the error-feedback term $K(\textbf{x}_k-\textbf{z}_k)$, which acts only on the error dynamics:
\begin{align}
    H=\begin{bmatrix}
        A\\A^2\\\vdots\\A^N
    \end{bmatrix},
    \quad
    G=\begin{bmatrix}
        B & 0 & \dots & 0 \\
        AB & B & \dots & 0 \\
        A^2B & AB & \dots & 0 \\
        \vdots & \vdots & \ddots & \vdots \\
        A^{N-1}B & A^{N-2}B & \dots & B
    \end{bmatrix}
\end{align}
The state across the finite horizon is vertically stacked then defined using the definitions of $G$ and $H$:
\begin{align}
    {\textbf{X}}=\begin{bmatrix}
        \textbf{x}(k+1)\\\textbf{x}(k+2)\\\vdots\\\textbf{x}(k+N)
    \end{bmatrix}\xrightarrow{}{\textbf{X}}=H\textbf{x}_{k}+G{\textbf{U}}\label{HGX_MPC}
\end{align}
where $\textbf{U}=[\textbf{u}_{0|k}^T\ \textbf{u}_{1|k}^T\ \dots\ \textbf{u}_{N-1|k}^T]^T$ is the stacked control sequence across the horizon.

Based on the tube-based MPC derivation in \cite{LANGSON2004125}, the system can be divided into a nominal and error component, such that:
\begin{align}
    \textbf{x}_k&=\textbf{z}_k+\textbf{e}_k\\
    \textbf{u}_k&=\textbf{v}_k+K(\textbf{x}_k-\textbf{z}_k) \label{eq:tubecontrollaw}
\end{align}
where $\textbf{z}_k$ and $\textbf{e}_k$ are the nominal and error components of the state respectively, $\textbf{v}_k$ is the nominal control component, and $K$ is a tunable gain matrix that ensures stability of $A+BK$. Equation~\ref{eq:tubecontrollaw} applies a feedback correction to keep the agent inside a bounded tube around the nominal trajectory, as seen in \cite{mammarella}. The nominal prediction matrices $H$ and $G$ above are consequently defined using the open-loop matrices $A, B$, as the nominal dynamics propagate under $A$ with nominal input $\textbf{v}_k$ only. The nominal state is propagated as $\textbf{z}_{k+1}=A_d\textbf{z}_k+B_d\textbf{v}_{0|k}$ from $\textbf{z}_0=\textbf{x}_0$, and the applied control $\textbf{u}_k$ of Eq. \ref{eq:tubecontrollaw} is saturated at $\pm u_{max}$ in simulation.\newline
\indent The quadratic cost function optimized over the finite horizon $N$ can be represented uniquely between the two controllers. The docking objective in TRMPC1 can be formulated as:
\begin{align}
  J_N^{\mathrm{TRMPC1}}(\mathbf{z}_k,\mathbf{v}_k)
  &= \sum_{i=0}^{N-1}\!\left(\tilde{\mathbf{z}}_{i|k}^T Q \tilde{\mathbf{z}}_{i|k} + \mathbf{v}_{i|k}^T R \mathbf{v}_{i|k}\right)
     + \tilde{\mathbf{z}}_{N|k}^T P \tilde{\mathbf{z}}_{N|k}, \nonumber\\
  \tilde{\mathbf{z}}_{i|k}
  &= \mathbf{z}_{i|k} - \begin{bmatrix}\mathbf{x}_{\mathrm{port},1}\\\mathbf{x}_{\mathrm{port},2}\end{bmatrix}.
\end{align}
where $Q, R$ are tuned to diagonal matrices of 2.25, 1.75 respectively, based on a refined grid search of potential matrices that minimize the timesteps where the control constraints are active. $P$ is the matrix that weights terminal cost, and is set to $P=Q$ as a simplification. The subscript notation represents the current time index as $k$ and the prediction step as $i$, therefore a term such as $\textbf{z}_{i|k}$ is the nominal state at time $k+i$ predicted from information available at time $k$. The formulation drives the stacked nominal state to the docking-port state, i.e., zero relative velocity at the two ports offset $\pm1.5$ m from the target center, which is a terminal docking criterion; holding a nonzero $x$-offset in the CW dynamics requires a small steady thrust ($u_1=-3n^2x$).\newline
\indent The design of the quadratic cost function for TRMPC2 can be formulated as:
\begin{align}
    J_N^{TRMPC2}(\textbf{z}_k,\textbf{v}_k)={}&\sum_{i=0}^{N-1}\left[\left(\textbf{z}_{i|k}-\textbf{x}_{0,k}\right)^TQ\left(\textbf{z}_{i|k}-\textbf{x}_{0,k}\right)+\textbf{v}_{i|k}^TR\textbf{v}_{i|k}\right]\nonumber\\&+\left(\textbf{z}_{N|k}-\textbf{x}_{0,k}\right)^TP\left(\textbf{z}_{N|k}-\textbf{x}_{0,k}\right)
\end{align}
where $Q, R$ are identity matrices, $P=Q$, and the deviation $(\textbf{z}_{i|k}-\textbf{x}_{0,k})$ penalizes departure from the initial state, which is ideal for the observer agents to hold their initial relative position with respect to the target. The reference $\textbf{x}_{0,k}=[\textbf{p}_k(0)^T\ \textbf{0}^T]^T$ consists of the position of agent $\textbf{C}_k$ at time $t_0=0\text{s}$, before the estimation window of duration $t_{est}=1200\text{s}$ for orbit determination and zero relative velocity, so that the observers hold station. Because the agents had an initial velocity in all three directions, this will require control correction to bring the agent back into their original formation.
\newline
\indent Several constraints are necessary to ensure safe operation. The constraints will be of the form $E\textbf{V}\leq W$ which follows the convention of tube-constrained MPC as seen in \cite{mammarella}, where $\textbf{V}=[\textbf{v}_{0|k}^T\ \textbf{v}_{1|k}^T\ \dots\ \textbf{v}_{N-1|k}^T]^T$ vertically stacks the nominal control inputs for all timesteps across the finite horizon.\newline
\indent First, the nominal control inputs are tightly bounded such that $\|\textbf{v}_{i|k}\|_\infty\leq u_{max}$ to prevent control saturation. This can be formulated as the expression below:
\begin{align}
    \begin{bmatrix}
        I_{n_u N}\\-I_{n_u N}
    \end{bmatrix}\textbf{V}\leq \begin{bmatrix}
        \textbf{1}_{n_u N}\cdot u_{max}\\\textbf{1}_{n_u N}\cdot u_{max}
    \end{bmatrix}
\end{align}
where $n_u$ is the dimension of the control input at a single timestep, and $u_{max}$ is defined in the original constraints set forth in Section \ref{sec:pf}. The matrices may be defined such that $E_{v}\textbf{V}\leq W_v$, where the $v$ subscript denotes a constraint on the nominal control $\textbf{v}_k$.\newline
\indent Second, a terminal velocity constraint must be enforced for TRMPC1 to ensure a safe contact speed. Let $C_v\in\mathbb{R}^{n_{vel}\times n}$ be a matrix of zeros and ones that extracts only the velocity components from the state vector $\textbf{z}_{N|k}\in\mathbb{R}^n$, such that $C_v\textbf{z}_{N|k}$ returns the velocity sub-vector. Recall Equation~\ref{HGX_MPC} and note that $H_N\in\mathbb{R}^{n\times n}$ and $G_N\in\mathbb{R}^{n\times n_u N}$ denote the $N$-th block row of $H$ and $G$ respectively, so that the terminal nominal state is:
\begin{align}
    \textbf{z}_{N|k}=H_N\textbf{z}_{0|k}+G_N\textbf{V}
\end{align}
where $G_N$ maps the full stacked nominal control sequence $\textbf{V}$ to the terminal predicted state. The inequality for the terminal speed never exceeding $v_{max}$ can be represented using the $\ell_\infty$ norm as:
\begin{align}
    \|C_v\textbf{z}_{N|k}\|_\infty \leq v_{max}
\end{align}
Inserting the definition of the terminal nominal state:
\begin{align}
    \|C_v\left(H_N\textbf{z}_{0|k}+G_N\textbf{V}\right)\|_\infty \leq v_{max}
\end{align}
The $\ell_\infty$ norm inequality $\|\cdot\|_\infty\leq v_{max}$ is equivalent to the element-wise two-sided linear constraint, yielding:
\begin{align}
    C_vG_N\textbf{V}&\leq \textbf{1}\,v_{max}-C_vH_N\textbf{z}_{0|k}\\
    -C_vG_N\textbf{V}&\leq \textbf{1}\,v_{max}+C_vH_N\textbf{z}_{0|k}
\end{align}
Formulating into the form $E\textbf{V}\leq W$:
\begin{align}
    \begin{bmatrix} C_v G_N \\ -C_v G_N \end{bmatrix}\textbf{V} \leq \begin{bmatrix} \textbf{1}\,v_{max} - C_v H_N\textbf{z}_{0|k} \\ \textbf{1}\,v_{max} + C_v H_N\textbf{z}_{0|k} \end{bmatrix}
\end{align}
This bound is enforced at the end of every $60$ s horizon regardless of the range to the target, so every plan must be able to brake within $60$ s, which is a likely source of the QP infeasibilities reported in Section \ref{sec:lhs}.\newline
\indent Finally, inter-agent collision avoidance is maintained for the two agents actively approaching the target to dock. This will be formulated using a separating hyperplane, inspired by those used for collision-free control barrier functions in \cite{wuliu_hyperplanes}, which set forth a separating hyperplane condition $n_{ij}^Ty_i\geq\gamma_{ij}\geq n_{ij}^Ty_j$, where $n_{ij}\in\mathbb{R}^3$ is a unit normal column vector in the separating direction, and $y_i, y_j$ are points on objects $G_i, G_j$. The condition can be compactly expressed as $n_{ij}^T(y_i-y_j)\geq 0$. Considering the relative position vector between two spacecraft $p_{rel}=p_i-p_j\in\mathbb{R}^3$ and a non-zero right-hand side to ensure a separation threshold greater than zero:
\begin{align}
    n_{ij}^T(p_i-p_j)\geq d_{min}
\end{align}
For any fixed unit vector $n_{ij}$, the Cauchy-Schwarz inequality gives $\|p_i-p_j\|\geq n_{ij}^T(p_i-p_j)$, so that $n_{ij}^T(p_i-p_j)\geq d_{min}$ implies $\|p_i-p_j\|\geq d_{min}$, and the half-space condition is a sufficient condition for the minimum Euclidean separation. Choosing $n_{ij}=p_{rel}/\|p_{rel}\|$ and multiplying by $\|p_{rel}\|$ gives the equivalent expression:
\begin{align}
    p_{rel}^T(p_i-p_j)\geq d_{min}\|p_{rel}\|
\end{align}
To incorporate this into the MPC problem, the relative position is expressed via the nominal prediction. Note that $p_i-p_j=H_{pos}\textbf{z}_0+G_{pos}\textbf{V}$, where $H_{pos}$ and $G_{pos}$ are the position-extracting sub-matrices of $H$ and $G$ respectively. For the stacked docking pair they are the differences of the two agents' blocks, so that $p_i-p_j$ is the relative position of the pair and no separate obstacle term is needed ($\hat{p}_{j}(\ell)=\textbf{0}$). For an agent and an external neighbor they are the agent's own blocks, and $\hat{p}_{j}(\ell)$ is the free-response position of the neighbor. The hyperplane normal is evaluated at each prediction step $\ell=1,\dots,N$ from the free-response prediction $\bar{p}_{rel,\ell}=H_{pos,\ell}\textbf{z}_0-\hat{p}_{j}(\ell)$ and held fixed within each solve, a linearization of the kind used in \cite{bonalli2019}, which re-linearizes until convergence whereas the normal here is frozen once per solve. A small safeguard keeps the normal defined if $\|\bar{p}_{rel,\ell}\|$ vanishes. Dividing the expression above by $\|p_{rel}\|$ and substituting $\hat{n}_\ell=\bar{p}_{rel,\ell}/\|\bar{p}_{rel,\ell}\|$ yields, for each step, a constraint of the form $E\textbf{V}\leq W$:
\begin{align}
    \hat{n}_\ell^T\left(H_{pos,\ell}\textbf{z}_0-\hat{p}_{j}(\ell)+G_{pos,\ell}\textbf{V}\right)&\geq d_{min}\\
    -\hat{n}_\ell^TG_{pos,\ell}\textbf{V}&\leq \|\bar{p}_{rel,\ell}\|-d_{min}
\end{align}
Stacking the $N$ rows, we arrive at $E_{coll}\textbf{V}\leq W_{coll}$ where:
\begin{align}
    E_{coll}=\begin{bmatrix}-\hat{n}_1^TG_{pos,1}\\\vdots\\-\hat{n}_N^TG_{pos,N}\end{bmatrix}\in\mathbb{R}^{N\times n_u N},\qquad W_{coll}=\begin{bmatrix}\|\bar{p}_{rel,1}\|-d_{min}\\\vdots\\\|\bar{p}_{rel,N}\|-d_{min}\end{bmatrix}\in\mathbb{R}^{N}
\end{align}
\indent Based on the objectives of each controller, the constraints may be specified for the agents as follows:
\begin{align}
    E_{TRMPC1}=\begin{bmatrix}
        E_v\\E_{vel}\\E_{coll}
    \end{bmatrix},
    \quad
    W_{TRMPC1}=\begin{bmatrix}
        W_v\\W_{vel}\\W_{coll}
    \end{bmatrix}\\
    E_{TRMPC2}=\begin{bmatrix}
        E_v
    \end{bmatrix},
    \quad
    W_{TRMPC2}=\begin{bmatrix}
        W_v
    \end{bmatrix}
\end{align}
\indent Finally, the constraints on state and control are tightened using Pontryagin differences to ensure the state and control continuously satisfy constraints. This is accomplished by bounding a tube around the nominal trajectory such that the enforced constraints are tighter than the original constraints, increasing robustness to disturbances. This is defined using the sets $\mathcal{X}$ and $\mathcal{U}$, where $\mathcal{X}$ is defined as the set of all states satisfying state-related constraints; this includes terminal velocity constraints and collision avoidance between the two chasers for TRMPC1, and $\mathcal{U}$ is defined as the set of all control inputs satisfying $\|u_i\|\leq u_{max}$ for $i=1,2,3$:
\begin{align}
    \textbf{z}_{i|k}&\in \mathcal{X}\ominus S_K(\infty)\\
    \textbf{v}_{i|k}&\in \mathcal{U}\ominus KS_K(\infty)\label{eqn:vik}
\end{align}
where the minimal robust positive invariant set of the error $\textbf{e}_{i|k}$ is defined as $S_K(\infty)=\bigoplus_{j=0}^{\infty}(A+BK)^j W$, with $W$ representing the set of bounded disturbances, which is tunable based on the problem. This implementation approximates $S_K(\infty)$ by summing the first $51$ terms ($j=0$ to $50$) of this Minkowski series.\newline
\indent Concretely, $K=-\mathrm{dlqr}(A_d,B_d,I_6,I_3)$ is the infinite-horizon linear-quadratic regulator (LQR) gain of the sampled dynamics, computed with unit weights and not retuned to the weights of TRMPC1, $A_K=A_d+B_dK$, and $W=\{w:\|w\|_\infty\leq\bar{w}\}$ with $\bar{w}=0.0012$ in SI units. Because $W$ is a box, the half-width of an approximation of $S_K(\infty)$ along state coordinate $i$, and of $KS_K(\infty)$ along control coordinate $m$, are
\begin{align}
    s_{x,i}=\bar{w}\sum_{j=0}^{50}\left\|e_i^TA_K^j\right\|_1,\qquad s_{u,m}=\bar{w}\sum_{j=0}^{50}\left\|e_m^TKA_K^j\right\|_1
\end{align}
The enforced constraints are tightened accordingly. The nominal control bound becomes $v_{lim}=u_{max}-\max_m s_{u,m}$; the terminal contact speed becomes $v_{max}^{t}=v_{max}-\max_{i\in\text{vel}}s_{x,i}$; and, because each agent may be displaced from its nominal by at most $\sqrt{3}\max_{i\in\text{pos}}s_{x,i}$ in Euclidean norm, the separation used in all collision-avoidance rows becomes $d_{min}^{nom}=d_{min}+2\sqrt{3}\max_{i\in\text{pos}}s_{x,i}$. For the parameters of Table \ref{table:simparams} this gives $v_{lim}=0.0490$ m/s$^2$, $v_{max}^{t}=0.0069$ m/s, and $d_{min}^{nom}=2.011$ m. A single scalar bound is applied to position and velocity, which tightens the contact-speed limit by $31\%$ ($0.0100$ to $0.0069$ m/s) but the separation by only $0.6\%$. The series is truncated at $50$ terms and the plant disturbance in simulation is uniform on $[-\bar{w}/2,\bar{w}/2]$ per state, so the tightening is an approximation rather than a certified invariant set: the omitted terms of the series (51 to 500) change the bound by less than numerical precision, the same bound $\bar{w}$ is applied to position and velocity states, and the tube accounts only for additive plant disturbances, excluding the Kalman filter estimation error and the mismatch between the nonlinear plant and the linearized model. In all collision-avoidance rows of this section and of Section \ref{sec:trmpc_full_collision}, $d_{min}$ is understood as $d_{min}^{nom}$.\newline
\indent Each quadratic program (QP) is solved with an active-set solver warm-started from the previous active set. If a solve fails, it is repeated from a cold start, then with the collision-avoidance right-hand sides clipped at zero (so that a momentarily violated hyperplane does not render the problem infeasible), and finally the previous nominal plan, shifted by one step, is applied. The previous plan is shifted by one step with zero appended as the terminal input. Only fallbacks in which the previous plan is applied count toward the abort threshold of Section \ref{sec:trmpc_pair_validation}; solves that succeed after the right-hand sides are clipped are not counted. Clipping relaxes the separation requirement when the predicted separation is below $d_{min}$ and is therefore a deliberate loss of the separation guarantee at those steps.
\subsection{Closed-Loop Evaluation of Candidate Docking Pairs}\label{sec:trmpc_pair_validation}
The COV-based task assignment in Sections \ref{sec:singlecov_alg_selection} and \ref{sec:dualcov_alg_selection} selects $\textbf{C}_{sel,1}, \textbf{C}_{sel,2}$ by minimizing a control-effort cost over the full $1200\text{s}$ window, either independently for each of the eight chasers or jointly for each candidate pair with a collision-avoidance penalty. However, the docking maneuver itself is ultimately executed by TRMPC1, whose finite-horizon cost $J_N^{TRMPC1}$ penalizes both state deviation and control effort and is re-optimized at every timestep over a receding horizon. This section formulates a closed-loop evaluation procedure to test this directly across candidate docking pairs.\newline
\indent The TRMPC1 receding-horizon cost is accumulated over the entire closed-loop simulation. Let the docking window from $t_0=0$ to $t_f=1200\text{s}$ (measured from the handoff at $t_{est}$) be discretized into $M=240$ simulation steps of length $\Delta t=T_s=5\text{s}$, indexed by $k=0,1,\dots,M-1$. At each simulation step $k$, TRMPC1 solves its finite-horizon optimization and applies only the first control move $\textbf{v}_{0|k}$ to the true (closed-loop) state $\textbf{x}_k$ via the tube control law of Equation~\ref{eq:tubecontrollaw}. The realized stage cost at step $k$ is therefore evaluated on the true closed-loop state and applied control rather than the nominal prediction, using the error of each docking agent from its docking port, $\textbf{e}_{i,k}=\textbf{x}_{i,k}-\textbf{x}_{port,i}$:
\begin{align}
    \ell(\textbf{x}_k,\textbf{u}_k)=\sum_{i\in\{p,q\}}\left(\textbf{e}_{i,k}^TQ\textbf{e}_{i,k}+\textbf{u}_{i,k}^TR\textbf{u}_{i,k}\right)
\end{align}
using the same $Q,R$ tuning as $J_N^{TRMPC1}$, and the full-horizon accumulated cost for a given candidate pair $(\textbf{C}_p,\textbf{C}_q)$ is defined as:
\begin{align}
    J_{full}^{TRMPC1}(\textbf{C}_p,\textbf{C}_q)=\sum_{k=0}^{M-1}\ell(\textbf{x}_k,\textbf{u}_k)\,\Delta t
\end{align}
This integrates the same quadratic penalty structure used in the receding-horizon optimization over the complete closed-loop trajectory, making $J_{full}^{TRMPC1}$ the natural TRMPC-consistent counterpart to the COV integral cost $J$, while still reflecting the constraint-handling and feedback correction unique to the tube-MPC formulation.\newline
\indent In addition to $J_{full}^{TRMPC1}$, further metrics are recorded for each candidate pair to characterize docking performance beyond the scalar cost:
\begin{align}
    \Delta V_{total}(\textbf{C}_p,\textbf{C}_q)&=\sum_{k=0}^{M-1}\left(\|\textbf{u}_{p,k}\|_2+\|\textbf{u}_{q,k}\|_2\right)\Delta t\label{eq:dvtotal}\\
    t_{dock}(\textbf{C}_p,\textbf{C}_q)&=\min\bigl\{k\Delta t : \|p_{i}(k)-p_{port,i}\|\leq\epsilon_{dock}\ \text{and}\nonumber\\&\qquad\|C_v\textbf{x}_{i}(k)\|\leq\epsilon_v,\ i\in\{p,q\}\bigr\}\label{eq:tdock}\\
    d_{min}^{realized}(\textbf{C}_p,\textbf{C}_q)&=\min_{0\leq k\leq M-1}\|p_p(k)-p_q(k)\|_2\label{eq:dminrealized}
\end{align}
where Equation~\ref{eq:dvtotal} is the total control effort summed across both docking agents, Equation~\ref{eq:tdock} is the first simulation time at which both agents simultaneously satisfy the docking position tolerance $\epsilon_{dock}=1$ m and arrival speed tolerance $\epsilon_v=0.02$ m/s (a looser, realized-speed criterion distinct from the contact-speed limit $v_{max}=0.01$ m/s, which constrains the predicted speed at the end of each horizon), and Equation~\ref{eq:dminrealized} is the minimum realized separation between the two docking agents (the same quantity over all $28$ agent pairs, $d_{min}^{fleet}$, is also recorded), which should remain above $d_{min}$ if the collision avoidance constraint is correctly enforced at every step. A constraint violation count $N_{viol}(\textbf{C}_p,\textbf{C}_q)$ is also recorded, defined as the number of timesteps $k$ for which either a control component exceeds $u_{max}$ before saturation or $\|p_p(k)-p_q(k)\|<d_{min}$, which can occur under the tube formulation if the realized disturbance exceeds $W$ or the true error leaves $S_K(\infty)$. A candidate pair is declared \emph{converged} if, at the end of the simulation, both docking agents are within $\epsilon_{dock}$ of their ports with speeds below $\epsilon_v$. Because the ports are $3$ m apart, these tolerances permit a separation of $1$ m between the two agents at arrival. \newline
\indent The evaluation procedure runs TRMPC1 and the six TRMPC2 instances independently for each candidate pair, holding all tuning parameters fixed and applying identical disturbance sequences, so that the comparison isolates the effect of the agents' initial states. The candidate set consists of the pairs selected by Cases I--III and the five pairs with the lowest dual-agent COV cost, and a simulation is terminated and marked non-converged if the QP solver falls back to the previous plan more than $15$ times. Candidates are ranked by $J_{full}^{TRMPC1}$ (and, separately, by $\Delta V_{total}$) among converged simulations, and for each case the rank and the regret $100\,(J_{full}-J_{full}^{best})/J_{full}^{best}$ relative to the best simulated candidate are reported. Because only a subset of the $\binom{8}{2}=28$ pairs is simulated, ``best'' refers to the best simulated candidate.\newline
\indent The dual-agent COV of Section \ref{sec:dualcov_alg_selection} is the coupled two-agent counterpart of the independent single-agent costs, so this evaluation tests directly whether either COV ranking transfers to the closed-loop TRMPC1 metric.

\subsection{Full Collision Avoidance Between Docking Agents and Station-Keeping Observers}\label{sec:trmpc_full_collision}
The collision avoidance constraint $E_{coll}\textbf{V}\leq W_{coll}$ derived in Section~\ref{sec:mpc} enforces a minimum separation only between the two agents actively executing the docking maneuver, $\textbf{C}_{sel,1}$ and $\textbf{C}_{sel,2}$. Because all eight spacecraft occupy the same local LVLH neighborhood throughout the mission (per the initial conditions in Table~\ref{table:initvalues}), the six remaining station-keeping observers are not explicitly protected from the docking agents' trajectories, nor are the docking agents explicitly protected from the observers. This section extends the separating-hyperplane formulation of Section~\ref{sec:mpc} to cover all cross-pairings between the docking subsystem and the station-keeping subsystem, as well as the pairings among the observers.\newline
\indent Let $\mathbf{C}_{\mathrm{sel},1}, \mathbf{C}_{\mathrm{sel},2}$ denote the two docking agents and let $\mathbf{C}_{\mathrm{obs},1},\dots,\mathbf{C}_{\mathrm{obs},6}$ denote the six station-keeping observers, where
\[
  \{\mathbf{C}_{\mathrm{obs},1},\dots,\mathbf{C}_{\mathrm{obs},6}\}
  = \{\mathbf{C}_1,\dots,\mathbf{C}_8\}\setminus\{\mathbf{C}_{\mathrm{sel},1},\mathbf{C}_{\mathrm{sel},2}\}.
\]
For a docking agent $\mathbf{C}_{\mathrm{sel},m}$ ($m=1,2$) and an observer $\mathbf{C}_{\mathrm{obs},j}$ ($j=1,\dots,6$), the constraint is derived exactly as in Section~\ref{sec:mpc}, with the observer's free-response position $\hat{p}_{\mathrm{obs},j}(\ell)$ playing the role of $\hat{p}_j(\ell)$. The resulting rows are
\begin{align}
    E_{coll,mj}=\begin{bmatrix}-\hat{n}_{mj,1}^TG_{pos,m,1}\\\vdots\\-\hat{n}_{mj,N}^TG_{pos,m,N}\end{bmatrix},\qquad W_{coll,mj}=\begin{bmatrix}\|\bar{p}_{mj,1}\|-d_{min}\\\vdots\\\|\bar{p}_{mj,N}\|-d_{min}\end{bmatrix}
\end{align}
where $\bar{p}_{mj,\ell}=H_{pos,m,\ell}\textbf{z}_{0}-\hat{p}_{obs,j}(\ell)$, $\hat{n}_{mj,\ell}=\bar{p}_{mj,\ell}/\|\bar{p}_{mj,\ell}\|$, and $G_{pos,m},H_{pos,m}$ are the position-extracting sub-matrices of $G$ and $H$ corresponding to the docking agent's own block of the stacked TRMPC1 state. Observer positions are predicted by zero-input propagation of the observer's current nominal state, which is the information available to TRMPC1 without iterating between controllers; this prediction neglects the thrust that an observer applies while returning to or holding its station. Holding a station offset from the target requires a steady thrust, and with zero input an observer at rest at $(250,250,250)$ m drifts about $1.8$ m in $60$ s, nearly the full $d_{min}$. The full constraint set for TRMPC1 is therefore extended to include twelve additional sets of $N$ rows, one for each of the $2\times 6$ docking-agent/observer pairings, such that:
\begin{align}
    E_{TRMPC1}^{ext}=\begin{bmatrix}
        E_v\\E_{vel}\\E_{coll}\\E_{coll,1j},\ j=1,\dots,6\\E_{coll,2j},\ j=1,\dots,6
    \end{bmatrix},
    \quad
    W_{TRMPC1}^{ext}=\begin{bmatrix}
        W_v\\W_{vel}\\W_{coll}\\W_{coll,1j},\ j=1,\dots,6\\W_{coll,2j},\ j=1,\dots,6
    \end{bmatrix}
\end{align}
where $E_{coll}, W_{coll}$ retain the inter-docking-agent constraint between $\textbf{C}_{sel,1}$ and $\textbf{C}_{sel,2}$ derived in Section~\ref{sec:mpc}, and all rows are re-evaluated at every TRMPC1 solve from the most recent nominal states.\newline
\indent Conversely, each station-keeping observer's own TRMPC2 problem must avoid the two docking agents and the five other observers. Let $\mathcal{A}_j$ denote these seven agents for observer $\textbf{C}_{obs,j}$. For each $q\in\mathcal{A}_j$ the same construction applies, with the obstacle trajectory $\hat{p}_q(\ell)$ given by the free response of agent $q$'s current nominal state:
\begin{align}
    E_{coll,jq}^{TRMPC2}=\begin{bmatrix}-\hat{n}_{jq,1}^TG_{pos,1}^{(obs)}\\\vdots\\-\hat{n}_{jq,N}^TG_{pos,N}^{(obs)}\end{bmatrix},\qquad W_{coll,jq}^{TRMPC2}=\begin{bmatrix}\|\bar{p}_{jq,1}\|-d_{min}\\\vdots\\\|\bar{p}_{jq,N}\|-d_{min}\end{bmatrix}
\end{align}
where $\bar{p}_{jq,\ell}=H_{pos,\ell}^{(obs)}\textbf{z}_{0,j}-\hat{p}_q(\ell)$ and $G_{pos}^{(obs)}, H_{pos}^{(obs)}$ are the position-extracting sub-matrices of the single-agent $G,H$ matrices used in observer $j$'s TRMPC2 prediction (Section~\ref{sec:mpc}). The extended TRMPC2 constraint set for each observer $\textbf{C}_{obs,j}$ becomes:
\begin{align}
    E_{TRMPC2,j}^{ext}=\begin{bmatrix}
        E_v\\E_{coll,jq}^{TRMPC2},\ q\in\mathcal{A}_j
    \end{bmatrix},
    \quad
    W_{TRMPC2,j}^{ext}=\begin{bmatrix}
        W_v\\W_{coll,jq}^{TRMPC2},\ q\in\mathcal{A}_j
    \end{bmatrix}
\end{align}
\indent This extension requires only that each agent's current nominal state be shared at every simulation step, which is available through the assumed position broadcast. Because all predictions are zero-input propagations, planned trajectories need not be exchanged and the seven TRMPC instances can be solved independently within a step. All added rows are linear in the respective decision variable $\textbf{V}$, so the QP grows by $13N$ rows for TRMPC1 and $7N$ rows for each TRMPC2. Because neighbors' own planned control is neglected in their predicted trajectories, the rows do not guarantee separation; an agent thrusting at $u_{max}$ can deviate from its free response by tens of meters over the $60$ s horizon, far more than the tube margin. Realized separations are therefore reported in Section~\ref{sec:simresults}.
\section{Simulation Results}\label{sec:simresults}
This section reports docking success, control effort, tracking cost, and realized separation for each assignment rule. The algorithms assume each chaser knows its own position from conventional GNSS navigation such as GPS, and each chaser broadcasts its own position such that each chaser knows the position of all other chasers in the formation. The sensor accuracy is quantified by a measurement noise of $\textbf{v}_k\sim\mathcal{N}(\textbf{0},2.25^2I_3)\ \mathrm{m}^2$ which is an assumption for the position accuracy of the relative measurements.\newline
\indent The parameters used in the simulations are listed in Table \ref{table:simparams}. The Kalman filter is initialized with a reference state equal to half the true initial state, $P_0=10^{8}I$, and process noise $Q_i=10^{-9}I$. Every closed-loop simulation within a formation uses the same random seed, so that the three assignment cases and all candidate pairs experience identical measurement and disturbance sequences. The plant is propagated with the nonlinear two-body relative dynamics of \cite{nonlinear_dynamics}, while the estimator, COV, and TRMPC use the linearized dynamics.
\begin{table}[!h]
\renewcommand{\arraystretch}{1.2}
\caption{Simulation Parameters}
\label{table:simparams}
\centering
\resizebox{\ifdim\width>\linewidth\linewidth\else\width\fi}{!}{%
\begin{tabular}{ll}
\hline
\textbf{Parameter} & \textbf{Value} \\ \hline
Mean motion $n$ & $0.00113\ \mathrm{s^{-1}}$ \\
Estimation duration $t_{est}$, measurement noise & $1200$ s, $\mathcal{N}(\textbf{0},2.25^2I_3)$ m$^2$ \\
MPC sampling period $T_s$, horizon $N$ & $5$ s, $12$ steps ($60$ s) \\
Closed-loop (docking) simulation length $t_f$ & $240$ steps ($1200$ s) \\
Control bound $u_{max}$ (per axis) & $0.05$ m/s$^2$ \\
Terminal contact speed $v_{max}$ & $0.01$ m/s \\
Minimum separation $d_{min}$ & $2$ m \\
Docking ports (agent 1, agent 2) & $(+1.5,0,0)$ m, $(-1.5,0,0)$ m \\
TRMPC1 weights $Q,R$ & $2.25I,\ 1.75I$ \\
TRMPC2 weights $Q,R$ & $I,\ I$ \\
Tube disturbance bound $\bar{w}$ & $0.0012$ (m and m/s) \\
Plant disturbance (per state, per step) & uniform on $[-\bar{w}/2,\bar{w}/2]$ \\
Dual-COV penalty weight $\sigma_0$ & $50$ \\
Docking tolerances $\epsilon_{dock},\epsilon_v$ & $1$ m, $0.02$ m/s \\
Fallback rule & abort a run after $15$ QP fallbacks \\ \hline
\end{tabular}}
\end{table}
\subsection{Multi-Agent Linearized Kalman Filter for Orbit Determination}
\begin{figure}[!h]
    \centering
    \includegraphics[width=0.5\linewidth]{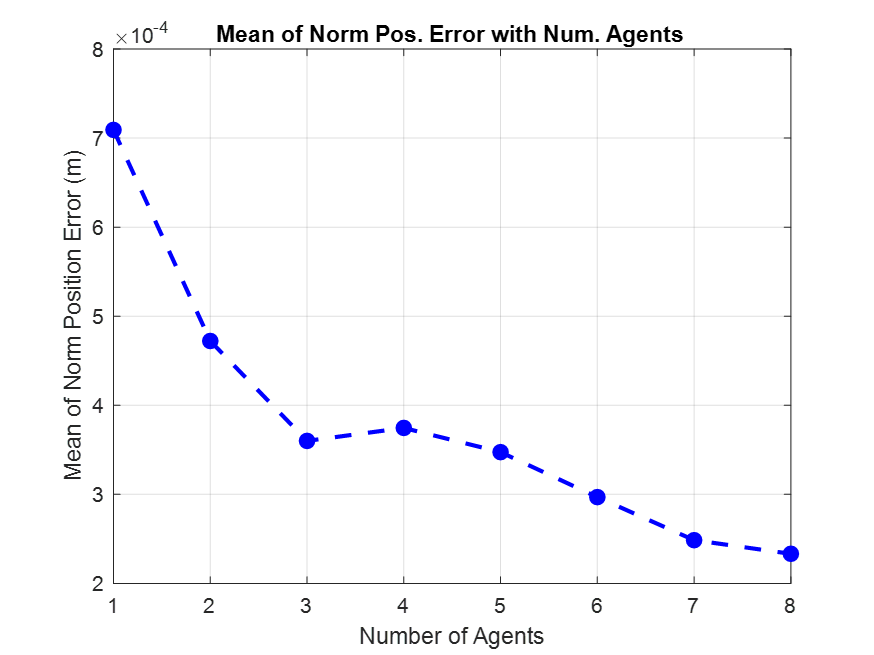}
    \caption{Estimation Accuracy Gained from Additional Agents}
    \label{fig:mean_norm_pos_error}
\end{figure}

\begin{figure}[!h]
    \centering
    \includegraphics[width=0.75\linewidth]{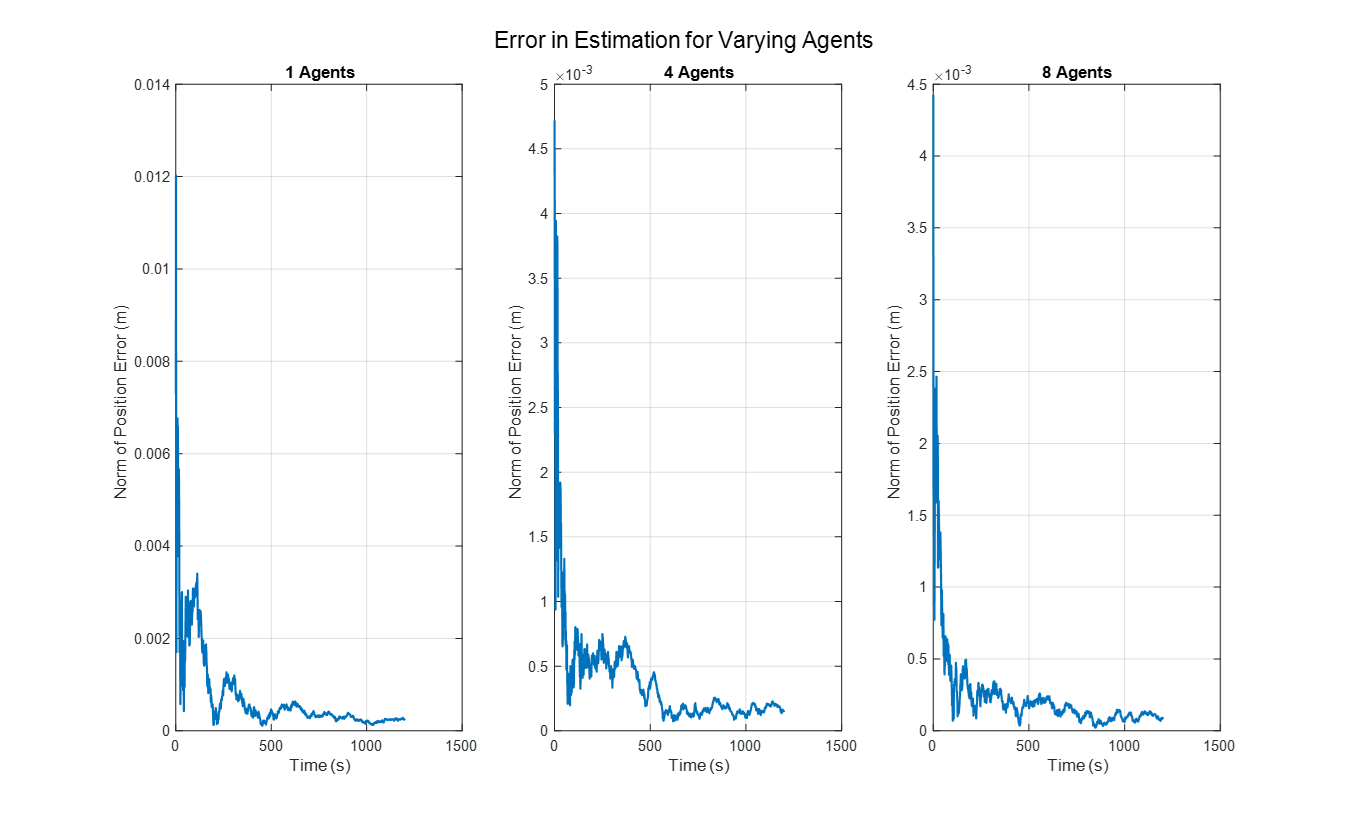}
    \caption{Norm of Position Estimation Error for Case of 1, 4, 8 Chaser Agents}
    \label{fig:iod_error_varying_agents}
\end{figure}

The initial estimation period $t_{est}=1200 s$ is simulated $8$ times for the case of $1, 2,\dots,8$ chaser spacecraft to quantify the accuracy gained from adding additional agents. The norm of all position errors in the simulation is computed for each case and plotted in Fig. \ref{fig:mean_norm_pos_error} against the number of agents. Observe that the multi-agent case is significantly more accurate than the single agent case, and that the mean error is not strictly decreasing as the number of agents increases; this is attributed to the random measurement noise, and averaging over several noise realizations would be expected to reduce this variation. Deploying additional agents in the spacecraft formation increases system redundancy as a safety measure, therefore deploying the maximum number of available agents is still ideal.\newline
\indent The history of estimates $\textbf{x}_{\text{hist}}$ produced from the Kalman filter is compared with the true positions $\textbf{x}_{\text{true}}$ in simulation to compute the normalized error of the target-state estimate, where $k$ is the number of agents contributing measurements, as:
\begin{align}
e_{est,k}
= \frac{\left\lVert \textbf{x}_{\text{hist},k}(1\!:\!3) - \textbf{x}_{\text{true},k}(1\!:\!3) \right\rVert}
{\left\lVert \textbf{x}_{\text{true},k}(1\!:\!3) \right\rVert}
\end{align}
\indent This error in estimation $e_{est,k}$ over the entire estimation period $[t_0,t_{est}]$ is visualized for the cases of 1, 4, and 8 agents as seen in Fig. \ref{fig:iod_error_varying_agents}.
The error is found to rapidly decrease once the agents begin collecting measurements, and the simulation with the maximum number of agents has the best estimation performance. For the baseline formation, the $8$-agent mean normalized position error is $2.2\times10^{-4}$ and the target position at $t_{est}$ is estimated to within $0.16$ m (velocity $4\times10^{-4}$ m/s); across the $100$ formations of Section \ref{sec:lhs} the position error at $t_{est}$ has a median of $0.10$ m and a maximum of $0.20$ m, well inside the $1$ m docking tolerance.
\subsection{Calculus of Variations for Optimal Docking Assignment}
\begin{figure}[!h]
    \centering
    \includegraphics[width=0.95\linewidth]{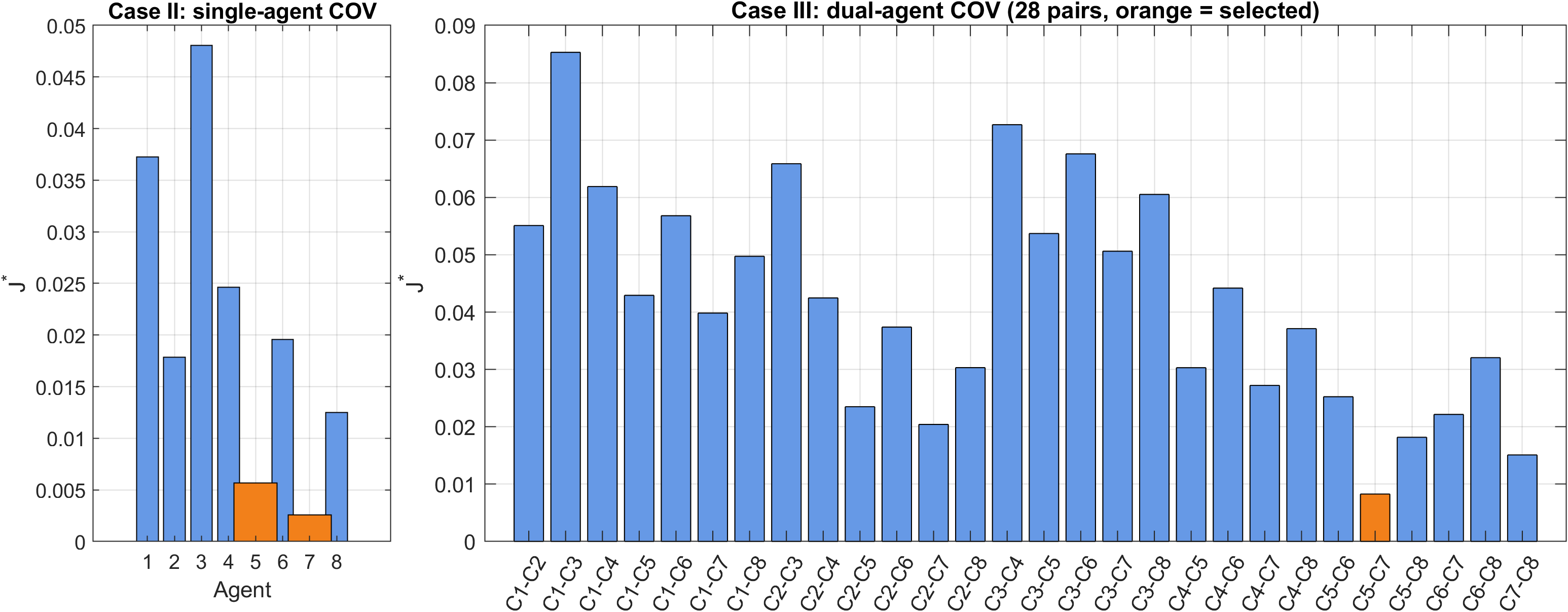}
    \caption{Left: Single-agent COV costs for all 8 agents (Case~II selection highlighted). Right: Dual-agent COV costs for all 28 candidate pairs (Case~III selection highlighted), baseline formation}
    \label{fig:cov_costs}
\end{figure}

The COV and TRMPC results in this subsection and the next are for the baseline formation of Table \ref{table:initvalues}; the variation across formations is addressed in Section \ref{sec:lhs}. The COV simulation results demonstrate strong potential for strategically assigning agents to the roles of docking agents and observation agents. The single-agent costs of the eight chasers and the dual-agent costs of the $28$ candidate pairs for the baseline formation are visualized in Fig. \ref{fig:cov_costs}.
\newline\indent The COV ultimately converged to a feasible optimal solution that satisfies the boundary conditions and constraints for each agent and each pair. The two agents with the minimum single-agent cost to dock are agents $\textbf{C}_7$ ($J^*=0.0026$) and $\textbf{C}_5$ ($J^*=0.0057$), and the dual-agent COV selects the same pair with $J^*=0.0083$, which equals the sum of the two single-agent costs to the displayed precision. The closest-agent baseline also selects $\textbf{C}_5$ and $\textbf{C}_7$, so the three cases coincide for the baseline formation. The open-loop COV solutions for $\textbf{C}_5$ and $\textbf{C}_7$ require $\Delta V=3.25$ and $2.15$ m/s ($5.4$ m/s in total, with peak accelerations below $0.007$ m/s$^2$), whereas the closed-loop docking of Section \ref{sec:simresults} uses $33.07$ m/s. The assignment cost is a minimum-energy transfer over $1200$ s, while TRMPC1 regulates to the ports over a $60$ s horizon and docks at $320$ s, so the COV cost ranks candidates but does not predict the executed effort. Moreover, $J$ integrates $\|u\|^2$ whereas $\Delta V_{total}$ integrates $\|u\|$, so the two rankings can differ even without the controller. Differences in cost to dock between agents arise from the combination of initial position and velocity in Table \ref{table:initvalues}, which the CW drift maps to different post-estimation ranges.
\subsection{Tube-Based Robust Model Predictive Control for Multi-Agent Spacecraft Docking \& Station Keeping}
\begin{figure}[!h]
    \centering
    \includegraphics[width=0.8\linewidth]{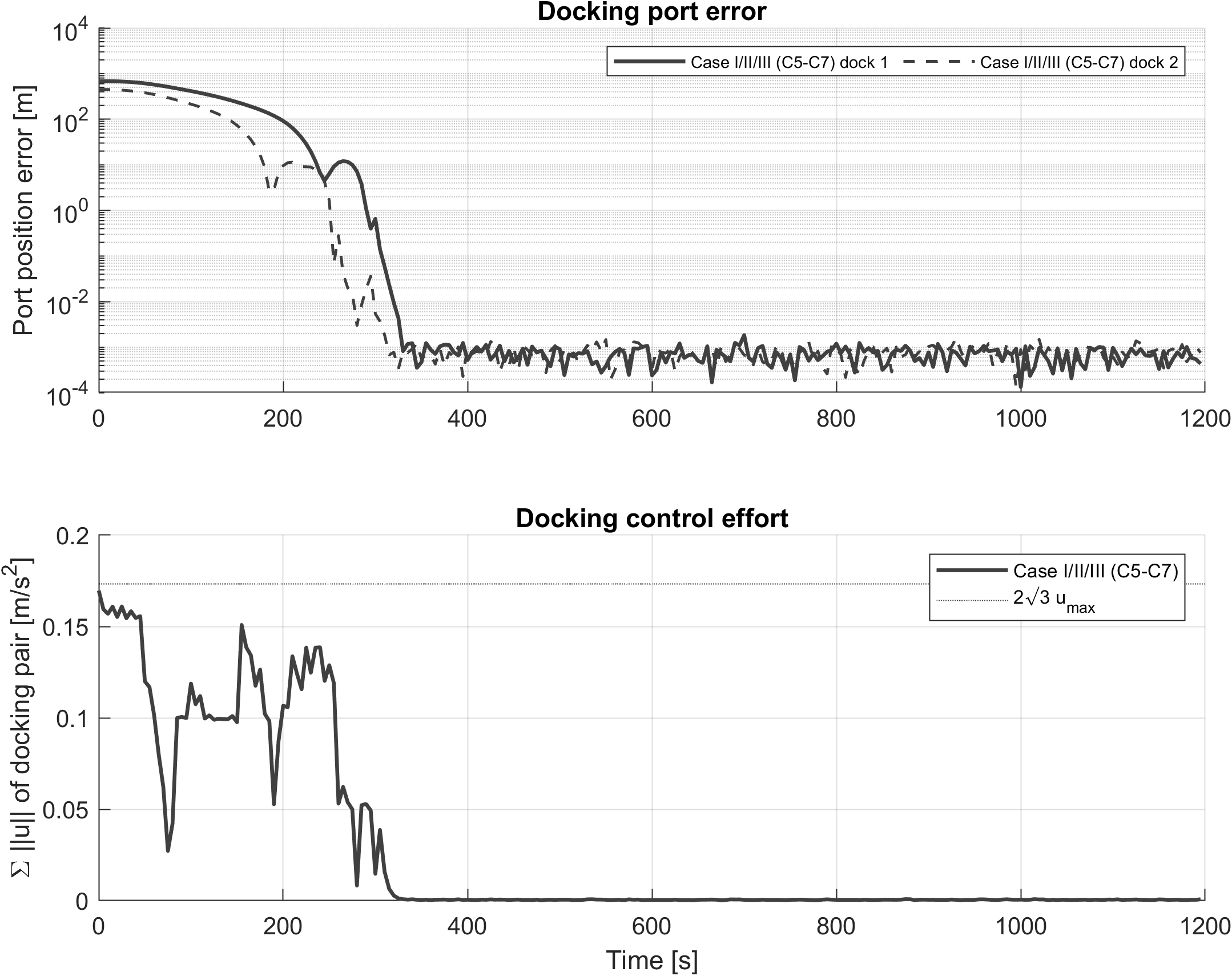}
    \caption{Docking Port Error (Top) and Summed Docking Control Effort (Bottom), Baseline Formation. The dotted line is $2\sqrt{3}\,u_{max}$, the largest possible value of the summed norm of the two docking agents' controls, reached only if all three axes of both agents saturate}
    \label{fig:docking_comparison}
\end{figure}

\begin{figure}[!h]
    \centering
    \includegraphics[width=0.6\linewidth]{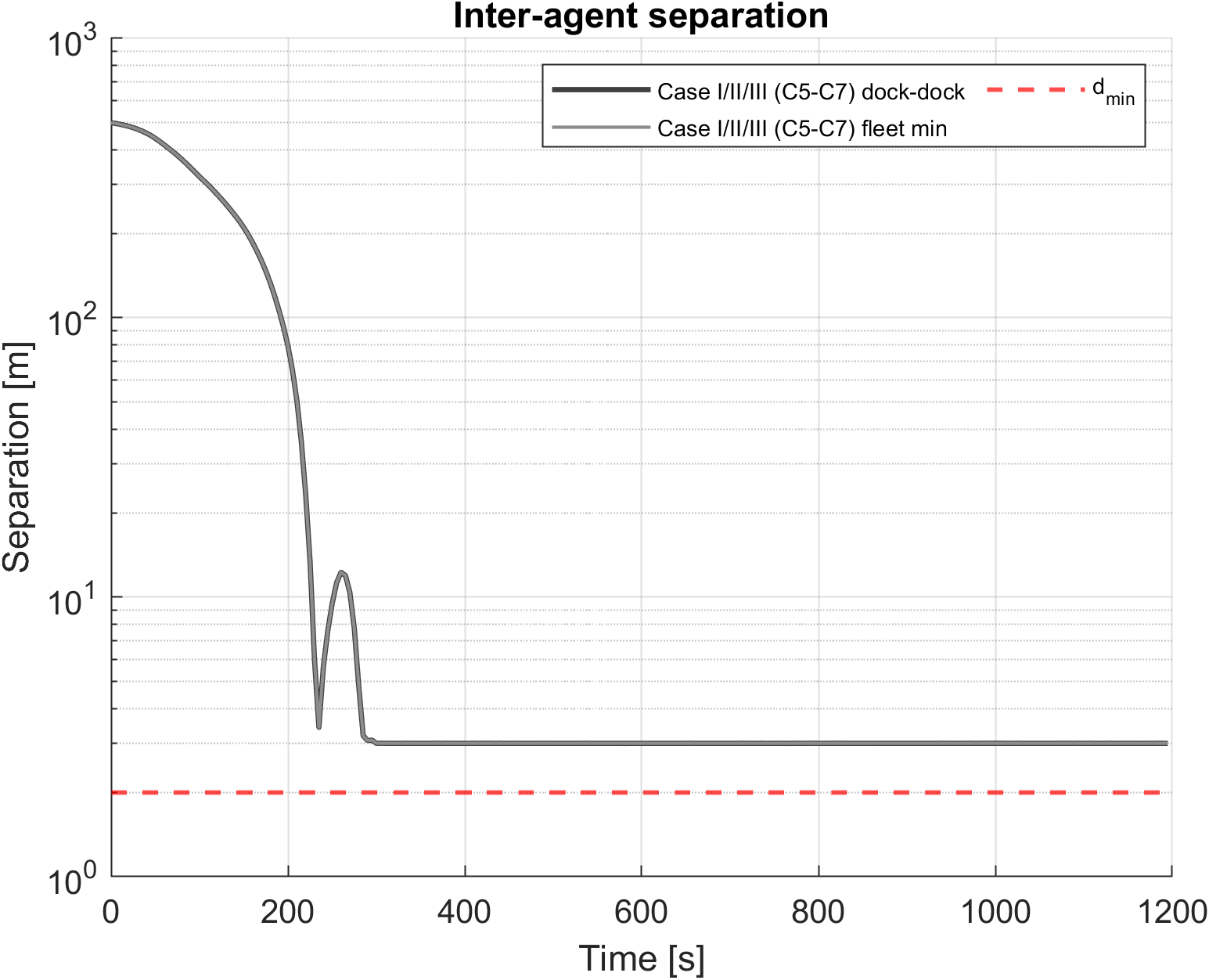}
    \caption{Docking-Agent Separation and Fleet-Minimum Separation versus Time, Baseline Formation}
    \label{fig:separation}
\end{figure}

\begin{figure}[!h]
    \centering
    \includegraphics[width=0.8\linewidth]{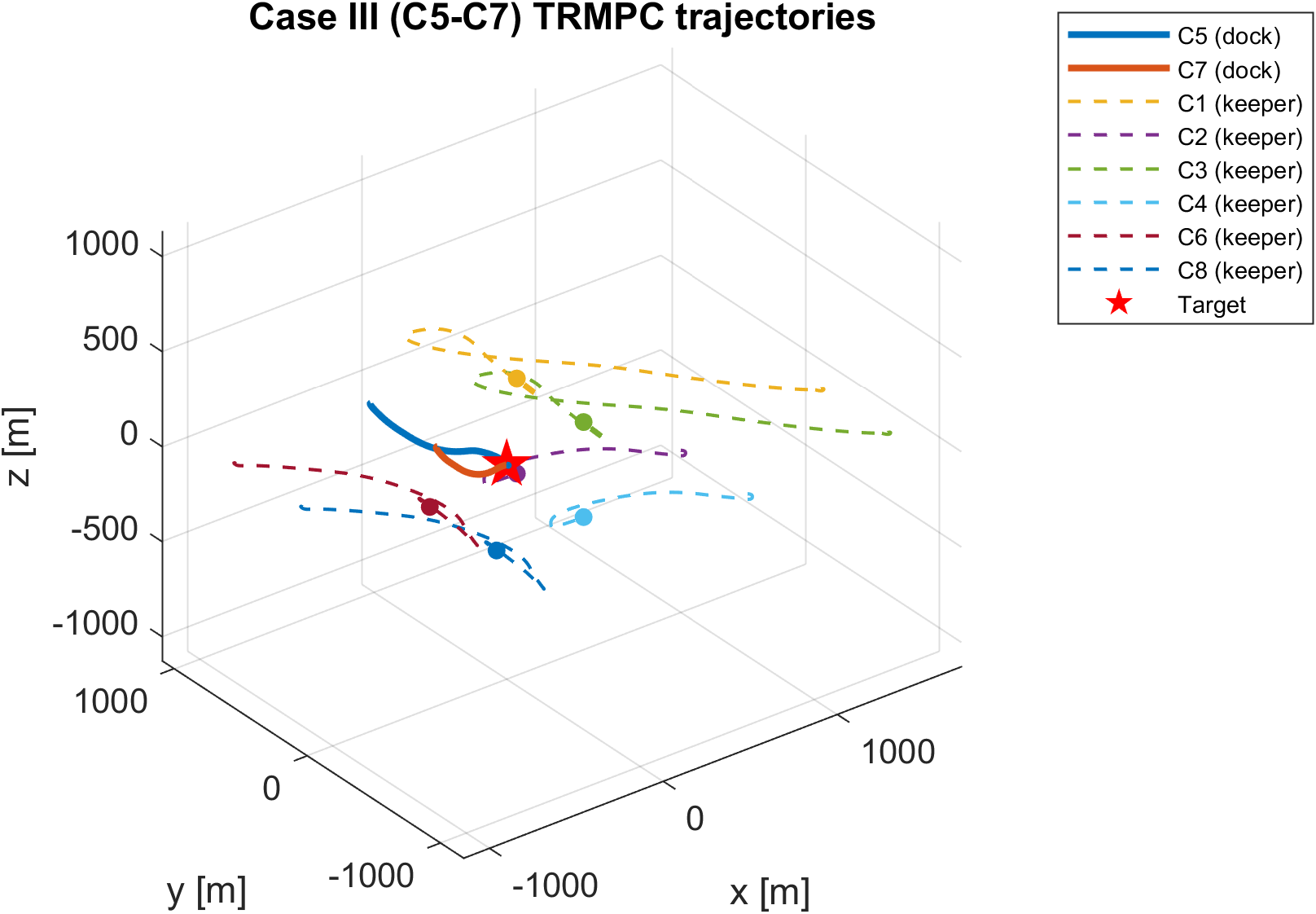}
    \caption{Closed-Loop Trajectories of the Docking Agents and Station-Keeping Observers, Baseline Formation}
    \label{fig:traj3d}
\end{figure}

The state information in the TRMPC simulations is available from the Kalman filter algorithm, and the agents deployed for docking are assigned based on the COV algorithm. After the two optimal docking agents have been assigned, the two docking agents proceed with the docking maneuver as controlled by TRMPC1, and the observer agents each begin an instance of the TRMPC2 station keeping algorithm. Recall that the TRMPC2 algorithm controls the observer agents to maintain a prescribed initial position; these simulations drive the observers to their position from the beginning of the simulation before the estimation period $t_{est}$.  \newline
\indent The algorithm demonstrates both agents successfully docking and all observer agents successfully returning to and maintaining their initial positions. For the baseline formation, the selected pair $\textbf{C}_5, \textbf{C}_7$ satisfies the docking criterion at $t_{dock}=320$ s after the start of the docking maneuver with a total docking control effort of $\Delta V_{total}=33.07$ m/s, both agents end within $0.001$ m of their ports, and no QP fallbacks occur. The six observers start between $766$ m and $1361$ m from their stations and are all within $5$ m of them by $810$ s after the start of docking at the latest. For reference, a minimum-energy return of the six observers over $1200$ s requires about $40$ m/s in total, compared with $5.4$ m/s for the docking pair. The minimum separation between any two agents over the simulation is $3.00$ m, above the tightened separation $d_{min}^{nom}=2.011$ m. The docking error and control histories are visualized in Fig. \ref{fig:docking_comparison}, the separations in Fig. \ref{fig:separation}, and the trajectories in Fig. \ref{fig:traj3d}. Because all three cases select the same pair for this formation, the three curves coincide, and the comparison between cases follows from the study in Section \ref{sec:lhs}.
\subsection{Study over Randomized Formation Initial Conditions}\label{sec:lhs}
The results presented in the preceding subsections correspond to a single formation initial condition, for which the three cases select the same pair. These results investigate whether COV-based task assignment improves closed-loop TRMPC performance across a broad set of formations. The full simulation pipeline (Kalman filter estimation, single-agent COV, dual-agent COV, and TRMPC for the candidate pairs) is executed for $100$ formations obtained by randomizing the sign of each agent's initial velocity on the fixed cube of Table \ref{table:initvalues}.

\subsubsection{LHS Simulation Design}
The initial position cubic formation is held fixed, and all eight chaser spacecraft are placed at the corners of a $d = 250$\,m half-side cube in the LVLH frame. The velocity of each agent is directed along its own position-corner direction with a magnitude of $0.2$\,m/s per axis, and the sign of this velocity, which ultimately determines whether its natural CW drift carries it toward or away from the target after the estimation window $t_{est}$, is the free variable. The signs are obtained by thresholding the first eight columns of a $100 \times 9$ Latin hypercube generated with \texttt{lhsdesign} using a fixed random seed. Because only $2^8=256$ sign combinations exist, this is a small discrete design rather than a continuous sample of initial conditions. $86$ of the $100$ formations have distinct sign vectors, and the remaining $14$ repeat the signs of another formation and differ from it only in the noise sequence, so the paired tests below are not strictly independent. The CW equations are also symmetric under reflection of the cube, so many formations are equivalent up to symmetry and the disagreements between rules reflect a limited set of distinct configurations. Continuous sampling of positions, velocity magnitudes, and directions would be needed to generalize. This design provides coverage of possible initial formations while allowing differences in the optimal task-assignment for comparison; the baseline formation of Table \ref{table:initvalues} is a separate configuration.

\subsubsection{Outcome Classification}
For each sample $s \in \{1,\dots,100\}$, the two agents selected under each method are recorded:
\begin{itemize}
    \item \textbf{Case~I} --- the two agents with the smallest Euclidean distance to the target at the end of the estimation period (closest-agent baseline);
    \item \textbf{Case~II} --- the two agents with the lowest individual single-agent COV cost $J^*$, selected independently;
    \item \textbf{Case~III} --- the pair $(i,j)$ minimizing the joint dual-agent COV cost $J^*_{ij}$ over all $\binom{8}{2}=28$ candidate pairs, with inter-agent collision-avoidance penalty included.
\end{itemize}
Each sample is then classified into one of five mutually exclusive categories based on whether any two of the three methods select the same pair of agents:
\begin{enumerate}
    \item \textit{All three agree} --- Cases~I, II, and III select the same pair (52 of 100 samples, 52\%).
    \item \textit{Case~I differs only} --- Cases~II and III agree but Case~I selects a different pair (25 of 100 samples, 25\%).
    \item \textit{Case~III differs only} --- Cases~I and II agree but Case~III selects a different pair (18 of 100 samples, 18\%).
    \item \textit{Case~II differs only} --- Cases~I and III agree but Case~II selects a different pair (1 of 100 samples, 1\%).
    \item \textit{All three differ} --- each method selects a distinct pair (4 of 100 samples, 4\%).
\end{enumerate}
Cases~I and II select different pairs in 30 samples, Cases~II and III in 23, and Cases~I and III in 47, so the choice of method matters in 48 of the 100 formations.

\subsubsection{Closed-Loop Evaluation}
\begin{figure}[!h]
    \centering
    \includegraphics[width=1\linewidth]{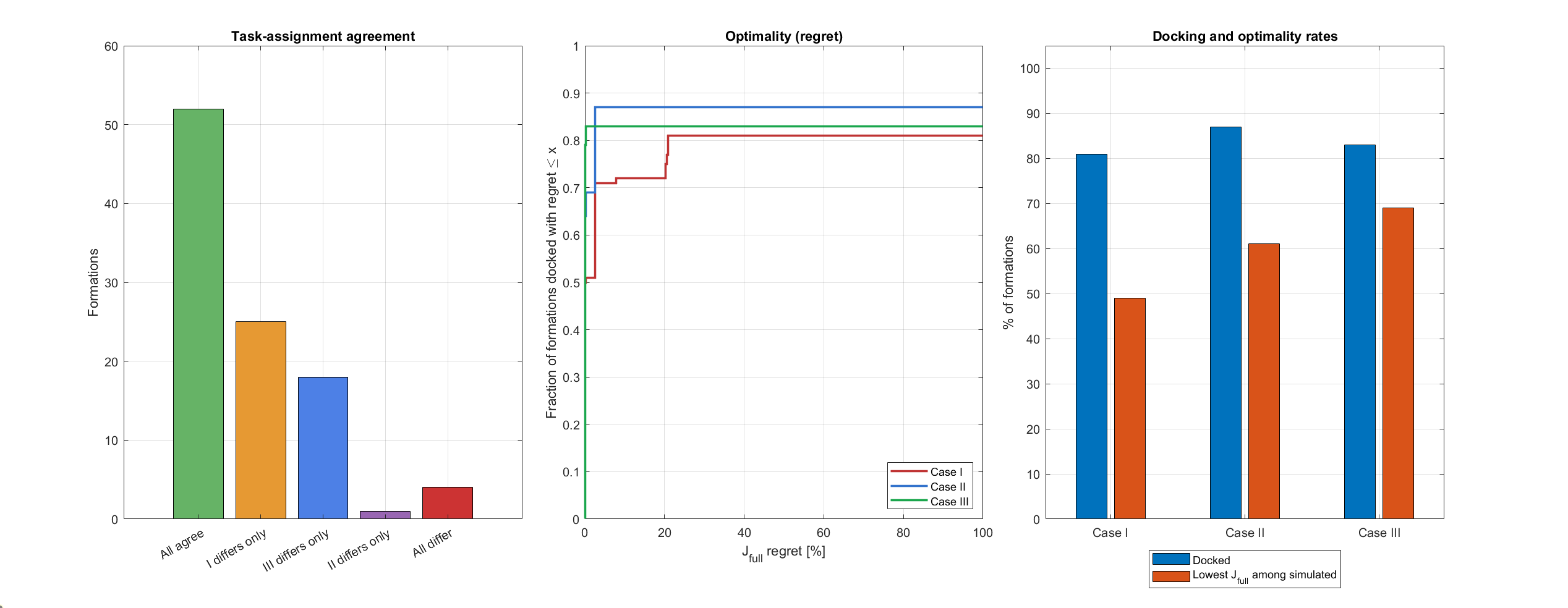}
    \caption{Left: task-assignment agreement categories over 100 formations. Center: fraction of the 100 formations in which the case docked with a $J_{full}$ regret (percent above the best simulated candidate) at or below the abscissa; the curves level off at each case's docking rate. Right: docking rate and lowest-$J_{full}$ rate for each case. Docked, $\geq2$ m: docked with a fleet-minimum separation of at least $d_{min}=2$ m throughout.}
    \label{fig:lhs_summary}
\end{figure}

For each sample, the pairs selected by Cases~I--III and the five pairs with the lowest dual-agent COV cost are simulated in closed loop under identical noise sequences, as described in Section \ref{sec:trmpc_pair_validation}. Of the $505$ simulations, $404$ docked, $77$ were terminated by the fallback rule, and $24$ finished without docking. Table \ref{table:lhs_outcomes} and Fig. \ref{fig:lhs_summary} summarize the outcome of each case. Observe that a terminated run is counted as not docked, so the docking fractions depend on the fallback rule. All three cases docked in $75$ formations and none docked in $11$. The mean $\Delta V$ in Table \ref{table:lhs_outcomes} is taken over each case's own docked formations and therefore compares different subsets; over the $75$ formations in which all three docked, the means are $32.95$, $32.23$, and $33.15$ m/s for Cases~I--III.
\begin{table}[!h]
\renewcommand{\arraystretch}{1.2}
\caption{Closed-Loop Outcomes of the Three Assignment Cases over 100 Formations}
\label{table:lhs_outcomes}
\centering
\resizebox{\ifdim\width>\linewidth\linewidth\else\width\fi}{!}{%
\begin{tabular}{lccccccc}
\hline
\textbf{Case} & \textbf{Docked (\%)} & \textbf{Docked, $\geq2$ m (\%)} & \textbf{Aborted (\%)} & \textbf{Not docked, not aborted (\%)} & \textbf{Lowest $J_{full}$ (\%)} & \textbf{Lowest $\Delta V$ (\%)} & \textbf{Mean $\Delta V$ (m/s)} \\ \hline
I (closest)      & 81 & 42 & 18 & 1 & 49 & 51 & 32.63 \\
II (single COV)  & 87 & 42 & 10 & 3 & 61 & 63 & 32.67 \\
III (dual COV)   & 83 & 36 & 13 & 4 & 69 & 46 & 33.69 \\ \hline
\end{tabular}}
\end{table}
Fig. \ref{fig:lhs_summary} is read as follows: the left panel counts the formations in each agreement category. The center panel measures optimality. For each formation and case, the regret $100\,(J_{full}-J_{full}^{best})/J_{full}^{best}$ is the percentage by which the tracking cost of the case exceeds that of the best docked candidate simulated in that formation (horizontal axis, in percent). The vertical axis is a fraction of the $100$ formations, not a percentage: the curve gives the fraction of formations in which the case docked with regret at or below the abscissa. The initial jump at zero is the fraction of formations in which the case attains the best cost, a curve that rises sooner is closer to the best candidate more often, and the curve levels off at the docking rate of the case, since a formation in which the case did not dock has no regret. The right panel gives, for each case, the percentage of formations in which it docked and in which it attained the lowest tracking cost among the simulated candidates.

\subsubsection{COV versus Closest-Agent Assignment}
Cases~I and II select different pairs in $30$ formations, and Table \ref{table:lhs_paired} compares them within each formation. Case~II docks in $8$ of these formations where Case~I does not, while Case~I docks in $2$ where Case~II does not (exact McNemar $p=0.11$, so this difference is not statistically significant). In the $14$ formations where both dock, Case~II uses less control effort in $12$ (median ratio $0.89$) and has a lower tracking cost in $12$ (median ratio $0.83$), docking $30$ s earlier at the median. Over all $100$ formations the effect is diluted because the two methods agree in $70$. The $p$-values are from Wilcoxon signed-rank tests on the paired differences. The medians are over the formations in which both cases dock.
\begin{table}[!h]
\renewcommand{\arraystretch}{1.2}
\caption{Paired Comparison in Formations Where the Two Cases Select Different Pairs (Medians over Formations Where Both Dock; Ratio of Second to First Case)}
\label{table:lhs_paired}
\centering
\resizebox{\ifdim\width>\linewidth\linewidth\else\width\fi}{!}{%
\begin{tabular}{lcccccc}
\hline
\textbf{Comparison} & \textbf{Pairs differ} & \textbf{Both dock} & \textbf{Only first / second docks} & \textbf{$\Delta V$ ratio ($p$)} & \textbf{$J_{full}$ ratio ($p$)} & \textbf{$t_{dock}$ diff. (s)} \\ \hline
I vs II   & 30 & 14 & 2 / 8 & $0.89$ ($6\times10^{-4}$) & $0.83$ ($1\times10^{-3}$) & $-30$ \\
I vs III  & 47 & 26 & 6 / 8 & $1.11$ ($0.79$)            & $0.98$ ($9\times10^{-6}$) & $+23$ \\
II vs III & 23 & 15 & 4 / 0 & $1.15$ ($1\times10^{-4}$) & $0.98$ ($6\times10^{-5}$) & $+35$ \\ \hline
\end{tabular}}
\end{table}

\subsubsection{COV Cost as a Predictor of Closed-Loop Cost}
For the $74$ formations with at least four docked candidates, the Spearman correlation between the dual-agent COV cost and the closed-loop tracking cost has a median of $1.00$ and is positive in all $74$; with the control effort the median is $0.70$ and the correlation is positive in $66$ of the $74$ formations. Each correlation uses between four and eight candidates. These correlations are computed over a candidate set restricted to low-COV-cost pairs, and both costs depend strongly on the initial proximity and velocity of a pair, so they show that the COV cost is a reliable ranking of candidates. Obtaining it requires one TPBVP per pair instead of a closed-loop simulation.

\subsubsection{Dual-Agent versus Single-Agent Assignment}
As shown in Section \ref{sec:dualcov_alg_selection}, the joint cost equals the sum of the single-agent costs whenever the collision-avoidance penalty is inactive, up to the port-specific terminal conditions. In this formation family the penalty rarely binds; the joint cost of the Case~III pair divided by the sum of its single-agent costs has a median of $0.998$ and never exceeds $1.02$ (the Case~II pair exceeds it in two formations). Cases~II and III select different pairs in $23$ formations, but the joint cost of the Case~III pair is lower than that of the Case~II pair by a median of only $0.2\%$, so most differences arise from near-ties, which the port-specific terminal conditions are enough to reorder; the two cases then simulate different pairs, which is why their closed-loop results differ even though their COV costs are nearly equal. In the $15$ of these formations where both dock, Case~III has a lower tracking cost in all $15$ but a higher control effort in $14$ (median ratio $1.15$) and a later docking time in $14$; Case~II docks in $4$ formations where Case~III fails, while the reverse never occurs (Table \ref{table:lhs_paired}). Case~III has the lowest tracking cost most often ($69\%$) and the lowest control effort least often ($46\%$), because the tracking cost is dominated by the state error accumulated during the approach while the control effort measures thrust. In the $18$ formations where only Case~III differs, it docks in $13$ against $17$ for the other two cases, with a mean control effort of $33.73$ m/s against $28.60$ m/s. With the formation spread over a cube of $250$ m half-side and $d_{min}=2$ m the penalty rarely binds, so the interaction-aware part of the joint formulation is not exercised; Case~III remains the only formulation that accounts for interaction between the agents and for port assignment, and its benefit in denser formations remains untested.

\paragraph{Realized Separation}
The collision-avoidance rows act on free-response predictions and are relaxed when a QP solve fails. In the baseline formation the minimum separation between any two agents is $3.00$ m. Across the docked runs of the formation study, however, the fleet-minimum separation (over all $28$ agent pairs and all time steps) falls below $d_{min}=2$ m in $39$ of $81$ docked runs of Case~I, $45$ of $87$ of Case~II, and $47$ of $83$ of Case~III, with median fleet minima of $2.01$, $1.67$, and $1.67$ m and worst cases of $0.41$, $0.41$, and $0.33$ m. The docking pair itself violates the separation or the control bound in $24$, $26$, and $40$ time steps in total over these runs. The separation requirement is therefore not met for the fleet as a whole in these formations. These counts are per case, so a simulation shared by several cases is counted once for each. In none of the $131$ case-runs with a fleet minimum below $d_{min}$ does the minimum occur at the handoff (the first two simulation steps), so the violations arise during the maneuver rather than from initial states already inside $d_{min}$. The minimum is attained between the two docking agents in $45$ of these case-runs and between two station-keeping observers in $86$, and never between a docking agent and an observer. This is consistent with the limitation that the collision-avoidance rows use free-response predictions of the other agents and are relaxed when a QP solve fails, but the cause was not isolated.

\paragraph{Failure Cases}
In $11$ of the $100$ formations none of the three selected pairs docks. Formation 50, the first formation in which all three methods select different pairs, is one of them: Case~I selects $\textbf{C}_3$--$\textbf{C}_4$, Case~II selects $\textbf{C}_5$--$\textbf{C}_6$, and Case~III selects $\textbf{C}_3$--$\textbf{C}_6$, yet none of the three pairs docks. The reported joint cost of $0.0800$ for the Case~II pair may be a non-minimizing extremal, since the penalized problem is nonconvex and was solved from a single initial guess. Because TRMPC has no terminal set, recursive feasibility is not guaranteed, and the fallbacks required over the $100$ formations ($547$, $309$, and $393$ for Cases~I--III) indicate that large initial velocities can drive the QPs infeasible. The constraint responsible was not isolated; the terminal contact-speed bound, which is enforced at the end of every $60$ s horizon regardless of range, and the linearized collision-avoidance rows are candidates, and diagnosing them is left to future work.

\paragraph{Summary}
Where single-agent COV and the closest-agent rule disagree, COV requires less control effort and has a lower tracking cost in the paired formations, and its cost ranks candidates consistently with the closed-loop cost. Its docking-rate advantage ($8$ versus $2$ formations) is not statistically significant and disappears when $2$ m fleet separation is also required ($42$ of $100$ formations for Cases~I and II). The joint dual-agent formulation attains the lowest tracking cost most often ($69\%$) but neither the lowest control effort nor a higher docking rate, and its penalty was rarely active in these formations, so its comparison with Case~II mainly reflects the change from center to port terminal states. Case~III is retained as the general formulation that prices interaction between agents and assigns specific ports.
\section{Conclusion}\label{sec:conclusion}
This paper formulated a multi-agent rendezvous and docking scenario for an eight-chaser formation with noisy relative-position measurements and mission-relevant control, speed, and separation constraints, and showed that multi-agent estimation, calculus of variations (COV) task assignment, and tube-based robust model predictive control (TRMPC) can be composed into a single estimation, assignment, and control architecture. Pooling measurements across chasers improves the relative state handed to the downstream algorithms, which supports deploying the maximum number of available agents. The principal contributions are the use of COV as the task-assignment criterion, in an independent single-agent form and in a joint dual-agent form whose collision-avoidance penalty enters the costate equations, and the two TRMPC formulations that execute the assignment: TRMPC1, a stacked two-agent docking controller with a terminal contact-speed constraint, and TRMPC2, a station-keeping controller that holds each remaining agent at its initial position, both with tightened control, speed, and separation constraints and with collision avoidance between all eight agents. The findings point to a division of labor between assignment and control. Single-agent COV is a practical screening rule when proximity alone is ambiguous, because it ranks candidate pairs consistently with the closed-loop cost from one TPBVP solution per pair, without requiring a closed-loop simulation of each candidate. The minimum-energy COV transfer and the receding-horizon docking maneuver may differ in total control expenditure; therefore, the assignment cost should be used as a ranking tool rather than a prediction of the control effort required for the docking maneuver. The joint dual-agent formulation did not improve on the single-agent assignment in these formations, because its collision-avoidance penalty is rarely active and the two costs then differ mainly through the port-specific terminal conditions. It remains the only formulation that prices interaction between agents and assigns specific ports, so its value as an architecture option for denser formations remains open. The realized fleet separation also shows that collision-avoidance rows are relaxed when a solve fails.\newline
\indent Future work should address the feasibility, safety, and generality gaps that emerged from this study. First, enforcing recursive feasibility and diagnosing which constraints drive QP aborts and non-convergent formations is needed before full deployment. Second, testing denser formations, continuous initial conditions, multi-seed evaluations across all candidate pairs, and joint port-assignment checks against non-convex dual-COV extrema would clarify when interaction-aware assignment pays off. Finally, coupling estimation error into the tube rather than treating the Kalman filter handoff as exact, and replacing truncated Minkowski approximations with certified invariant sets, would enhance constraint satisfaction when estimation errors and disturbances are present.

\bibliographystyle{elsarticle-num}
\bibliography{elsarticle-template-num}

\end{document}